\documentclass[
  aps,
  prb,
  reprint,
  superscriptaddress,
  amsmath,
  amssymb,
  floatfix,
  nofootinbib,
  longbibliography
]{revtex4-2}

\usepackage{graphicx}
\usepackage{bm}
\usepackage{mathtools}

\makeatletter
\@ifundefined{UseHookWithArguments}{}{%
  \def\label#1{%
    \@bsphack
    \begingroup
    \UseHookWithArguments{label}{1}{#1}%
    \protected@write\@auxout{}%
      {\string\newlabel{#1}{{\@currentlabel}{\thepage}%
      {\@currentlabelname}{\@currentHref}{\@kernel@reserved@label@data}}}%
    \endgroup
    \@esphack}%
  \let\ltx@label\label
}
\makeatother
\usepackage[colorlinks=true,citecolor=blue,linkcolor=blue,urlcolor=blue]{hyperref}
\AtBeginEnvironment{thebibliography}{\raggedright}

\newcommand{\vk}{\bm{k}}
\newcommand{\vQ}{\bm{Q}}
\newcommand{\br}{\bm{r}}

\newcommand{\ee}{\mathrm{e}}
\newcommand{\LOone}{\mathrm{LO1}}
\newcommand{\LOtwo}{\mathrm{LO2}}
\newcommand{\nav}{n_{\mathrm{av}}}

\begin{document}

\title{Defect-Mediated Melting and Charge-\texorpdfstring{$4e$}{4e}
Superconductivity of a Checkerboard Larkin--Ovchinnikov State}

\author{Pengyi Chen}
\affiliation{Hefei National Research Center for Physical Sciences at the
Microscale and School of Physical Sciences, University of Science and
Technology of China, Hefei, Anhui 230026, China}
\affiliation{Shanghai Research Center for Quantum Science and CAS Center for
Excellence in Quantum Information and Quantum Physics, University of Science
and Technology of China, Shanghai 201315, China}
\affiliation{Hefei National Laboratory, University of Science and Technology
of China, Hefei 230088, China}

\author{Kaichao Zhang}
\affiliation{Hefei National Research Center for Physical Sciences at the
Microscale and School of Physical Sciences, University of Science and
Technology of China, Hefei, Anhui 230026, China}
\affiliation{Shanghai Research Center for Quantum Science and CAS Center for
Excellence in Quantum Information and Quantum Physics, University of Science
and Technology of China, Shanghai 201315, China}
\affiliation{Hefei National Laboratory, University of Science and Technology
of China, Hefei 230088, China}

\author{Junru Wu}
\affiliation{Hefei National Research Center for Physical Sciences at the
Microscale and School of Physical Sciences, University of Science and
Technology of China, Hefei, Anhui 230026, China}
\affiliation{Shanghai Research Center for Quantum Science and CAS Center for
Excellence in Quantum Information and Quantum Physics, University of Science
and Technology of China, Shanghai 201315, China}
\affiliation{Hefei National Laboratory, University of Science and Technology
of China, Hefei 230088, China}

\author{Lin Sun}
\affiliation{Shanghai Research Center for Quantum Science and CAS Center for
Excellence in Quantum Information and Quantum Physics, University of Science
and Technology of China, Shanghai 201315, China}
\affiliation{Hefei National Laboratory, University of Science and Technology
of China, Hefei 230088, China}

\author{Chuping Li}
\affiliation{Hefei National Research Center for Physical Sciences at the
Microscale and School of Physical Sciences, University of Science and
Technology of China, Hefei, Anhui 230026, China}
\affiliation{Shanghai Research Center for Quantum Science and CAS Center for
Excellence in Quantum Information and Quantum Physics, University of Science
and Technology of China, Shanghai 201315, China}
\affiliation{Hefei National Laboratory, University of Science and Technology
of China, Hefei 230088, China}

\author{Yuxuan Wu}
\affiliation{Hefei National Research Center for Physical Sciences at the
Microscale and School of Physical Sciences, University of Science and
Technology of China, Hefei, Anhui 230026, China}
\affiliation{Shanghai Research Center for Quantum Science and CAS Center for
Excellence in Quantum Information and Quantum Physics, University of Science
and Technology of China, Shanghai 201315, China}
\affiliation{Hefei National Laboratory, University of Science and Technology
of China, Hefei 230088, China}

\author{Dingli Yuan}
\affiliation{Hefei National Research Center for Physical Sciences at the
Microscale and School of Physical Sciences, University of Science and
Technology of China, Hefei, Anhui 230026, China}
\affiliation{Shanghai Research Center for Quantum Science and CAS Center for
Excellence in Quantum Information and Quantum Physics, University of Science
and Technology of China, Shanghai 201315, China}
\affiliation{Hefei National Laboratory, University of Science and Technology
of China, Hefei 230088, China}

\author{Zhiqiang Wang}
\affiliation{Hefei National Research Center for Physical Sciences at the
Microscale and School of Physical Sciences, University of Science and
Technology of China, Hefei, Anhui 230026, China}
\affiliation{Shanghai Research Center for Quantum Science and CAS Center for
Excellence in Quantum Information and Quantum Physics, University of Science
and Technology of China, Shanghai 201315, China}
\affiliation{Hefei National Laboratory, University of Science and Technology
of China, Hefei 230088, China}

\author{Qijin Chen}
\email[Corresponding author: ]{qjc@ustc.edu.cn}
\affiliation{Hefei National Research Center for Physical Sciences at the
Microscale and School of Physical Sciences, University of Science and
Technology of China, Hefei, Anhui 230026, China}
\affiliation{Shanghai Research Center for Quantum Science and CAS Center for
Excellence in Quantum Information and Quantum Physics, University of Science
and Technology of China, Shanghai 201315, China}
\affiliation{Hefei National Laboratory, University of Science and Technology
of China, Hefei 230088, China}

\date{\today}

\begin{abstract}
We study the stability and thermal melting of checkerboard
Larkin--Ovchinnikov (LO2) order in the spin-imbalanced attractive
Hubbard model on a square lattice. We extrapolate the
Bogoliubov--de Gennes free energies to an infinite momentum basis and
construct their lower convex envelope at fixed spin densities.
At $U/t=4.5$ and $T/t=0.04$, a broad LO2 region and two smaller
LO2 pockets survive phase separation. A separate calculation of the
projected $G_0G$ susceptibility shows that both stripe and checkerboard
states are stable against pair fluctuations that shift all ordering
momenta together. In LO2, a half vortex binds a half dislocation along
each modulation axis. The calculated stiffnesses favor joint melting
via these composite defects in the central region. In both pockets,
full dislocations have the lowest bare unbinding scale, allowing
uniform charge-$4e$ superconductivity to survive.
At low density the pair dispersion
is nearly degenerate along a ring. Its large radial curvature
maintains the superfluid stiffness, while its small tangential
curvature lowers the dislocation energy. Monte Carlo simulations of a
phase model exhibit both routes and a third in which vortices
proliferate first, leaving charge-density-wave order.
\end{abstract}

\maketitle

\section{INTRODUCTION}

Spin population imbalance disfavors conventional zero-momentum pairing
and can thereby shift the minimum of the pair dispersion to a finite momentum,
leading to the Fulde--Ferrell--Larkin--Ovchinnikov (FFLO) states
\cite{FuldeFerrell1964,LarkinOvchinnikov1965}.
Finite-momentum pairing has been studied extensively in spin-imbalanced
superconductors and ultracold Fermi gases. In ultracold gases, optical
lattices provide independent control over the band structure,
dimensionality, filling, and polarization
\cite{Koponen2006FFLO,MoreoScalapino2007,LohTrivedi2010,
Wolak2012,Kinnunen2018Review,AgterbergEtAl2020}.
In lattice systems, the underlying Fermi-surface geometry can strongly
modify both the stability of the FFLO phase and the structure of its
ordering wave vectors.

For attractive fermions on a two-dimensional square lattice, microscopic
studies have found sizable regimes of finite-momentum pairing using
mean-field, Bogoliubov--de Gennes, and diagrammatic Monte Carlo approaches
\cite{ChiesaZhang2013,BaarsmaTorma2016,Gukelberger2016,KarmakarMajumdar2016}.
Unidirectional Larkin--Ovchinnikov order is favored over broad regions of
the square-lattice phase diagram
\cite{ChiesaZhang2013,BaarsmaTorma2016}, while multidirectional FFLO
structures are also possible in two dimensions
\cite{Shimahara1998,Wang2006FFLO}.
In particular, square or checkerboard modulations can compete with
unidirectional stripe states, with their relative stability depending on
the pairing symmetry, filling, polarization, and interaction strength
\cite{Shimahara1998,Wang2006FFLO,ChiesaZhang2013}.
A square lattice naturally supports symmetry-related pairing momenta along
the two crystal axes.  Simultaneous condensation at
$\pm Q\hat{x}$ and $\pm Q\hat{y}$ then produces a checkerboard LO state,
which we denote as LO2, in contrast to the unidirectional stripe LO1
state.

The long-wavelength physics of an LO state is qualitatively different
from that of a uniform superfluid because it simultaneously breaks the
global $U(1)$ symmetry and spatial translations, an example of
intertwined order~\cite{FradkinKivelsonTranquada2015}.  This intertwined
symmetry breaking permits topological defects carrying both vorticity and
dislocation charge
\cite{AgterbergTsunetsugu2008,RadzihovskyVishwanath2009}.
In two dimensions, the proliferation of vortices and dislocations can
therefore produce melting sequences beyond those of an ordinary
superfluid or crystal
\cite{KosterlitzThouless1973,NelsonHalperin1979,Young1979}.
For pair-density-wave (PDW) and LO states, translational order can in particular
be destroyed while a spatially uniform charge-$4e$ superconducting order
survives
\cite{BergFradkinKivelson2009,AgterbergTsunetsugu2008,
RadzihovskyVishwanath2009,FernandesOrthSchmalian2019}.
Most discussions of this mechanism have focused on unidirectional stripe
order~\cite{BergFradkinKivelson2009Theory,Radzihovsky2011}.  Other
multidirectional PDWs also admit defect-mediated descendant phases, with
allowed defects depending on the condensate geometry
\cite{AgterbergGeracieTsunetsugu2011}. In a checkerboard LO state,
the modulation forms a square solid locked by the underlying lattice.
Single-valuedness of all four condensates constrains the allowed defects.

We ask how this constraint and the microscopic stiffnesses determine
which defects proliferate first. We compare
the canonical free energies of the competing pairing patterns and
allow for phase separation. We then use a Kadanoff--Martin $G_0G$
pair-fluctuation construction
\cite{KadanoffMartin1961,ChenStajicTanKosztin2005,
MalyJankoLevin1999,Thouless1960}
to examine shifts of the optimized LO momenta. The checkerboard has
one common phase $\theta$ and two translational phasons $\phi_x,\phi_y$.
Their stiffnesses probe different directions of the pair dispersion.
This distinction explains how a dilute checkerboard can lose
translational order while retaining charge-$4e$ coherence.
Finally, we test the competing melting routes with parallel-tempering
Monte Carlo simulations of a phase model.

\section{Microscopic model and competing states}

\begin{figure}[t]
 \centering
 \includegraphics[width=\columnwidth]{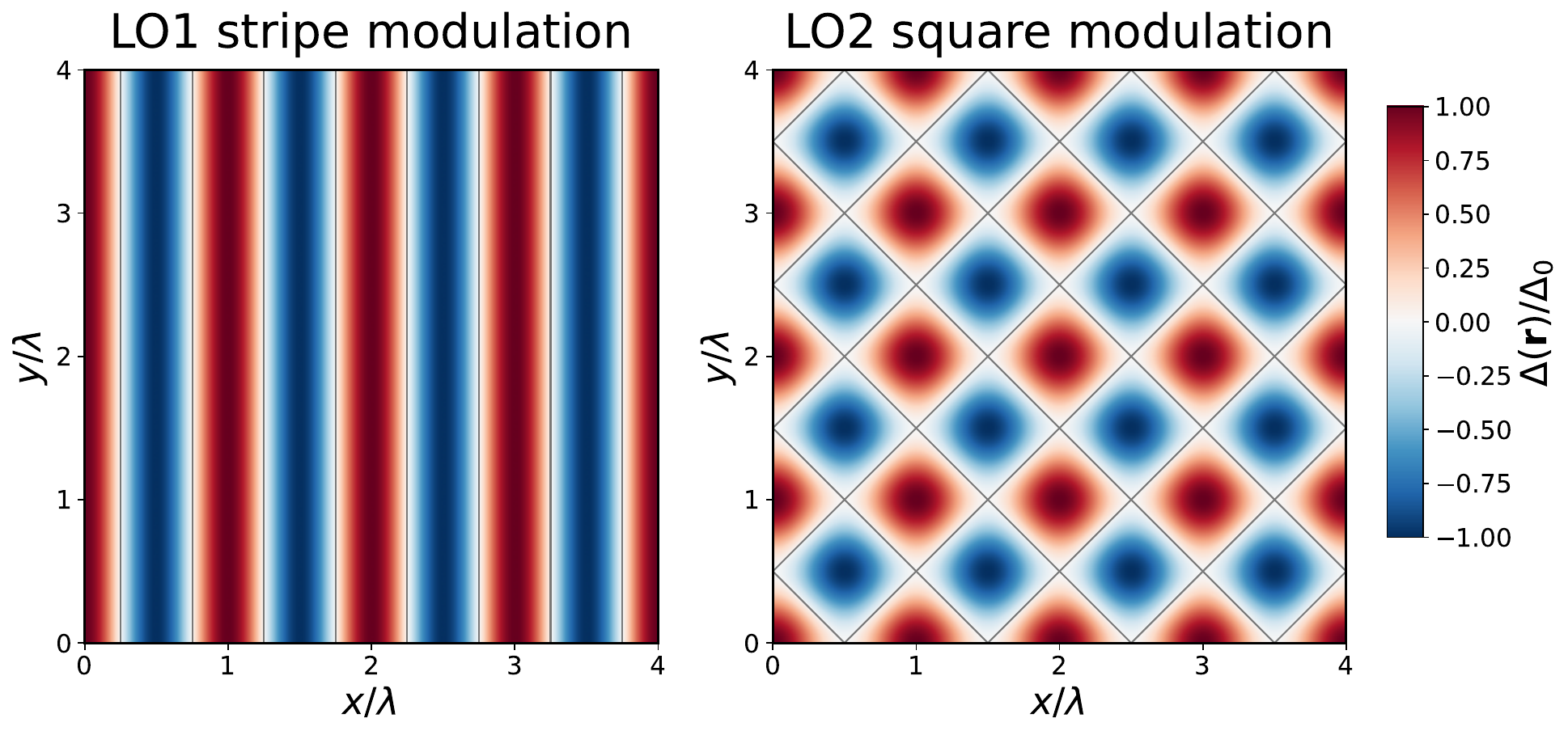}
 \caption{Real-space modulation of the unidirectional LO1 state (left) and
 checkerboard LO2 state (right).  Red and blue denote opposite signs of the
 real pairing field.}
 \label{fig:modulations}
\end{figure}

We consider the attractive Hubbard model
\begin{equation}
 H=-t\sum_{\langle ij\rangle,\sigma}
 \left(c_{i\sigma}^{\dagger}c_{j\sigma}+\mathrm{H.c.}\right)
 -\sum_{i,\sigma}\mu_{\sigma}n_{i\sigma}
 -U\sum_i n_{i\uparrow}n_{i\downarrow},
 \label{eq:hubbard}
\end{equation}
where $U>0$ and $\mu_{\uparrow,\downarrow}=\mu\pm h$. We set the lattice
spacing to unity and use $t$ as the energy unit. In the numerical
calculations we measure single-particle energies from the bottom of the
band. Along with the normal state ($\Delta=0$), we compare
\begin{align}
 &\Delta_{\mathrm{BCS}}(\br)=\Delta,\nonumber\\
 &\Delta_{\mathrm{FF}}(\br)=\Delta\ee^{i\vQ\cdot\br},\nonumber\\
 &\Delta_{\LOone}(\br)=2\Delta\cos(Qx),\nonumber\\
 &\Delta_{\LOtwo}(\br)=2\Delta\,[\cos(Qx)+\cos(Qy)].
 \label{eq:ansatze}
\end{align}
The last two patterns are illustrated schematically in Fig.~\ref{fig:modulations}.  LO1 is a
stripe PDW, whereas LO2 forms a square array of extrema and nodal lines.

In an incommensurate LO state each particle couples to two (LO1) or
four (LO2) hole states, which in turn couple to further particle states.
Successive scattering by the condensate thus generates an infinite
momentum basis. We retain a spinor with balanced particle-hole truncation
of dimension $2n_{\rm dim}$ for LO1 and $4n_{\rm dim}^2$ for LO2.
Here $n_{\rm dim}$ denotes the number of particle/hole operators in one
direction. We diagonalize the Bogoliubov--de Gennes (BdG) matrix at each
$\vk$ and normalize the thermodynamic potential to account for repeated
fermion modes.

\begin{figure}[!t]
 \centering
 \includegraphics[width=0.88\columnwidth]{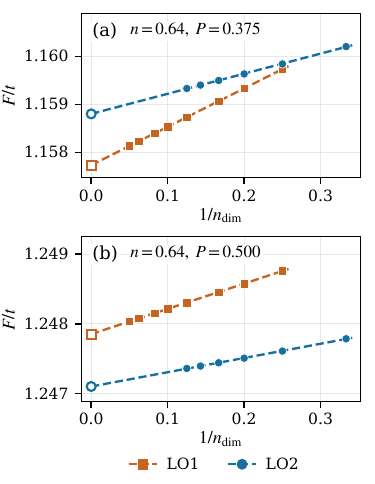}
 \caption{Canonical free energies of LO1 and LO2 at $U/t=4.5$,
 $T/t=0.04$, and $n=0.64$, for (a) $P=0.375$ and (b) $P=0.500$.
 We measure single-particle energies from the bottom of the band.
 The free energies shown here exclude the Hartree term, which is
 common to both states at fixed densities. Filled symbols show the
 optimized solutions, dashed lines the linear fits, and open symbols
 the extrapolated values.}
 \label{fig:extrapolation}
\end{figure}

The thermodynamic volume is normalized to unity, with momentum sums taken
as normalized Brillouin-zone averages.  We denote the grand potential and
Helmholtz free energy by $\Omega$ and $F$, respectively.
The BdG calculation directly yields the grand potential and spin densities
in the grand-canonical ensemble at fixed $(\mu,h)$.  To construct the
canonical phase diagram, we impose fixed target densities, parametrized by
\begin{equation}
 \nav=\frac{n_\uparrow+n_\downarrow}{2},\qquad
 m=\frac{n_\uparrow-n_\downarrow}{2}.
 \label{eq:densities}
\end{equation}
The phase diagram uses the total filling $n=2\nav$ and polarization
$P=(n_\uparrow-n_\downarrow)/n=m/\nav$. For each trial $(\Delta,Q)$
we adjust $(\mu,h)$ to reproduce the two target densities using
$n_\sigma=-\partial\Omega/\partial\mu_\sigma$. The Legendre transform gives
\begin{equation}
 F=\Omega+2\mu\nav+2hm=\Omega+\mu n+hnP.
 \label{eq:legendre}
\end{equation}
We minimize $F$ over the pairing amplitude and momentum of each
branch at fixed densities. We include the common Hartree contribution
when comparing states at different densities below.
Sections~1 and 2 of the Supplemental Material (SM) give the LO1 and
LO2 spinors, the BdG matrix elements, the normalization of $\Omega$,
and the density equations.

\section{Finite-dimensional extrapolation}

The physical LO solution is obtained by extrapolating to
$n_{\mathrm{dim}}\to\infty$, which removes the truncation of the momentum basis.
The leading finite-truncation corrections to the grand potential at fixed
$(\mu,h)$ and to the Helmholtz free energy at fixed $(\nav,m)$ have the forms
\begin{equation}
 \begin{aligned}
 \Omega(n_{\mathrm{dim}})&=\Omega_\infty+
 \frac{a}{n_{\mathrm{dim}}}+O(n_{\mathrm{dim}}^{-2}),\\
 F(n_{\mathrm{dim}})&=F_\infty+
 \frac{b}{n_{\mathrm{dim}}}+O(n_{\mathrm{dim}}^{-2}).
 \end{aligned}
 \label{eq:extrapolation}
\end{equation}
The leading $1/n_{\mathrm{dim}}$ correction arises from the open boundaries
of the truncated momentum basis, whose relative weight scales as the inverse
of its linear extent. Figure~\ref{fig:extrapolation} compares the two
LO branches at $n=0.64$ for two polarizations. We optimize each branch
independently at every cutoff. At both polarizations, the optimized
free energies of LO1 and LO2 vary almost linearly with $1/n_{\rm dim}$
($R^2>0.9997$ for all four fits). We therefore extrapolate to
$1/n_{\rm dim}=0$ to include repeated scattering by the condensate
to all orders.
The intercept difference $(F_{\LOtwo}-F_{\LOone})/t$ changes from
$1.07\times10^{-3}$ at $P=0.375$ to $-7.51\times10^{-4}$ at $P=0.500$.
The small energy splitting makes this extrapolation important for
locating the LO1--LO2 boundary. For the phase diagram we use
$n_{\rm dim}=8,12,16$ for LO1 and $3,4,5$ for LO2.
Both these shorter sequences and the full fits in
Fig.~\ref{fig:extrapolation} favor LO1 at $P=0.375$ and LO2 at
$P=0.500$ (see Sec.~3 of the SM).

\section{Canonical phase diagram}

In spin-imbalanced Fermi gases, phase separation (PS) can preempt
uniform superfluidity~\cite{ZhangWangShangGao2022,ChenHeChienLevin2006}.
Koponen \emph{et~al.}~\cite{Koponen2007PhaseSeparation} compared the
free energies of single phases and a BCS--normal mixture at fixed spin
populations. We extend this comparison to all mixtures at fixed
average spin densities.
For $\bm\rho=(\nav,m)$ the single-phase free energy is
\begin{equation}
 F_{\rm hom}(\bm\rho)=\min_s F_s(\bm\rho)-U(\nav^2-m^2),
 \label{eq:hartree-hom}
\end{equation}
where $s$ runs over the normal state and the four pairing patterns
in Eq.~\eqref{eq:ansatze}. The uniform Hartree term
$-U n_\uparrow n_\downarrow$ is common to these branches at fixed
densities. It changes the energy of a mixture because the densities
of its constituents differ. We construct the lower convex envelope
$F_{\rm hull}$ in the two conserved densities $\bm\rho$ and convert
the result to $(n,P)$ for plotting. Phase separation lowers the free
energy wherever
\begin{equation}
 F_{\rm hull}(\bm\rho)<F_{\rm hom}(\bm\rho).
 \label{eq:phase-separation}
\end{equation}

\begin{figure*}[t]
 \centering
 \includegraphics[width=0.79\textwidth]{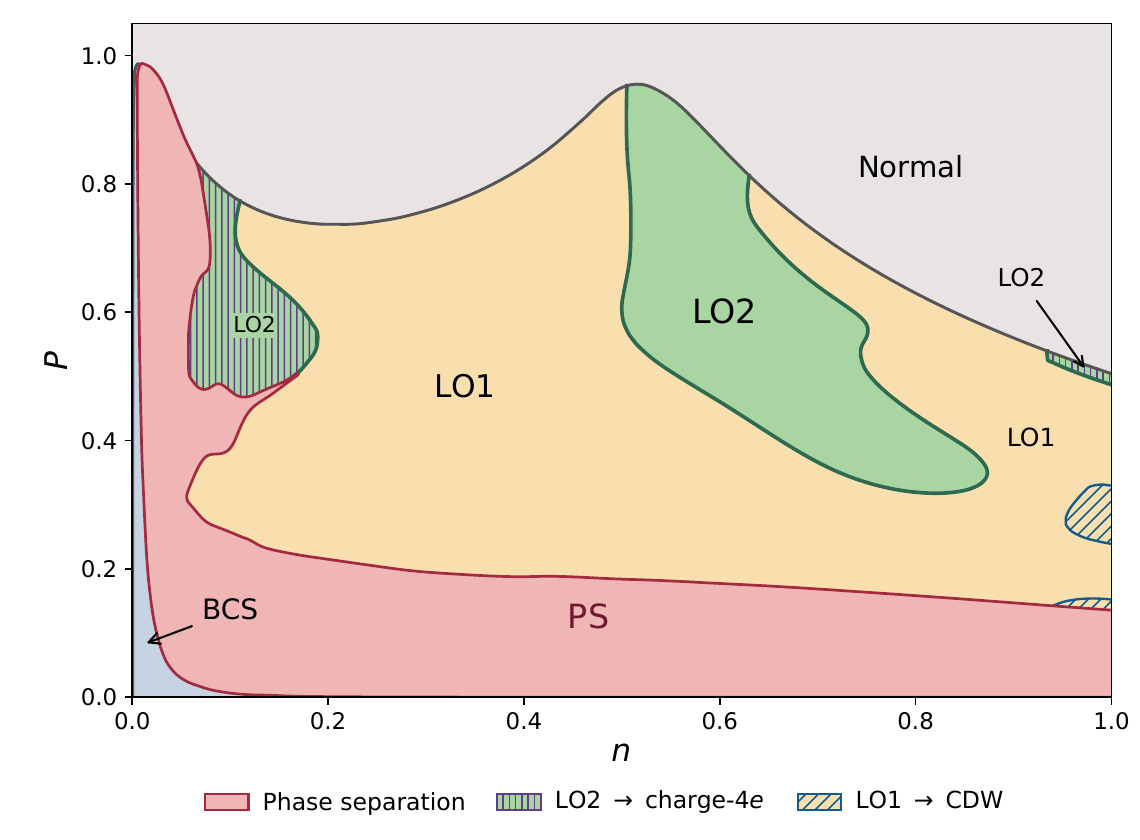}
 \caption{Canonical phase diagram at $U/t=4.5$ and $T/t=0.04$,
 including the uniform Hartree energy. Red shading marks the main
 region of phase separation (PS). Hatching identifies melting routes
 inferred from the microscopic stiffnesses. Purple stripes indicate
 dislocation-first melting of LO2 toward uniform charge-$4e$ order.
 Blue stripes indicate vortex-first melting of LO1 toward a
 charge-density wave (CDW).}
 \label{fig:phase}
\end{figure*}

Figure~\ref{fig:phase} shows the resulting phase diagram.
At large $n$, phase separation confines the BCS state to a narrow
interval near $P=0$, consistent with the suppression of homogeneous
polarized superfluidity found by Kujawa-Cichy and
Micnas~\cite{KujawaCichyMicnas2011}. Phase separation also preempts
the resolved FF regions. Three distinct regions of checkerboard
order are separated by the stripe phase LO1.
The largest extends from $n\simeq0.50$ to $0.87$. A dilute LO2 pocket
borders the phase-separated region, and a second small pocket lies
near half filling at $P\simeq0.5$. At high polarization we locate
the onset of pairing from the linearized gap equation at fixed densities.
Sections~3 and 4 of the SM present the single-phase diagram
(Fig.~S1) and describe how we construct the lower convex envelope
and locate the phase-separation boundary.

\section{Stability against pair fluctuations}

The instability of the FF state to pair fluctuations found in
Ref.~\cite{WangCheZhangChen2018} motivates a related test for LO
order. We ask whether a common displacement $\bm q_g$ of the LO
pairing momenta lowers the static inverse pair kernel.
We use the Kadanoff--Martin $G_0G$ construction, retaining the particle--particle
ladder in the equation-of-motion hierarchy
\cite{KadanoffMartin1961,ChenStajicTanKosztin2005},
\begin{equation}
 \Sigma=tG_0,\qquad \chi=G_0G,
 \label{eq:km-closure}
\end{equation}
where products abbreviate momentum--frequency convolutions and pairing-vertex
contractions, and $U>0$.  We use
$\sum_K\equiv T\sum_{\omega_n}\sum_{\mathbf k}$ and
$\sum_{\mathcal P}\equiv T\sum_{\Omega_\ell}\sum_{\bm q_g}$.
One line of the pair bubble is bare and the other contains the
pairing self-energy.

Let $R$ be the real $0/1$ pairing matrix of all condensate momenta
in the LO state. Define
$S_R=\operatorname{Tr}(RR^\dagger)$ and $\tilde R=R/\sqrt{S_R}$.
The physical pairing block is $\Delta_R=\Delta R$, where $\Delta$
is the amplitude of each Fourier component.
We denote the pair four-momentum by $\mathcal P=(\bm q_g,i\Omega_\ell)$.
The $G_0G$ ladder is a matrix in the space of folded pair channels.
The bare channel vertex is
$\Gamma^{\mu\nu}=R^\mu R^\nu\delta^{\mu\nu}$, where
$\mu=(\mu_1,\mu_2)$ labels two folded components.  The corresponding
matrix ladder has the form
\begin{equation}
 \boldsymbol t(\mathcal P)
 =-\left[U^{-1}\mathbf 1-\boldsymbol\chi(\mathcal P)\right]^{-1},
 \label{eq:pair-tmatrix-main}
\end{equation}
with the inverse taken over the active pair channels.
We evaluate its inverse kernel along the BdG pairing pattern using
$\chi(\mathcal P)=\langle\tilde R|\boldsymbol\chi(\mathcal P)|\tilde R\rangle$.
For unequal spin populations, this projection gives the spin-symmetric
singlet bubble
\begin{align}
 \chi(\mathcal P)&=\frac{1}{2}\bigl[\chi_{\uparrow\downarrow}(\mathcal P)
                   +\chi_{\downarrow\uparrow}(\mathcal P)\bigr],\nonumber\\
 \chi_{\uparrow\downarrow}(\mathcal P)&=\sum_K
  \operatorname{Tr}\!\left[G_{0\uparrow}(K)\tilde R
 G_{\downarrow}^{\mathsf T}(\mathcal P-K)\tilde R^\dagger\right],\nonumber\\
 \chi_{\downarrow\uparrow}(\mathcal P)&=\sum_K
  \operatorname{Tr}\!\left[G_{\uparrow}(K)\tilde R
 G_{0\downarrow}^{\mathsf T}(\mathcal P-K)\tilde R^\dagger\right].
 \label{eq:pair-feedback}
\end{align}
The transpose follows from the pair indices and is immaterial for the real
BdG saddle used here.  Each term contains exactly one dressed line.
The projected inverse kernel is
\begin{equation}
 \kappa_R(\mathcal P)=-\langle\tilde R|\boldsymbol t^{-1}(\mathcal P)|\tilde R\rangle
 =U^{-1}-\chi(\mathcal P).
 \label{eq:pair-projected-kernel-main}
\end{equation}
For an on-site interaction, all spinor pairs with the same total
momentum share one Fourier amplitude of the gap. Projecting the inverse
ladder onto $\tilde R$ tests a common shift of all ordering momenta
at fixed relative amplitudes.

\begin{figure}[t]
 \centering
 \includegraphics[width=\columnwidth]{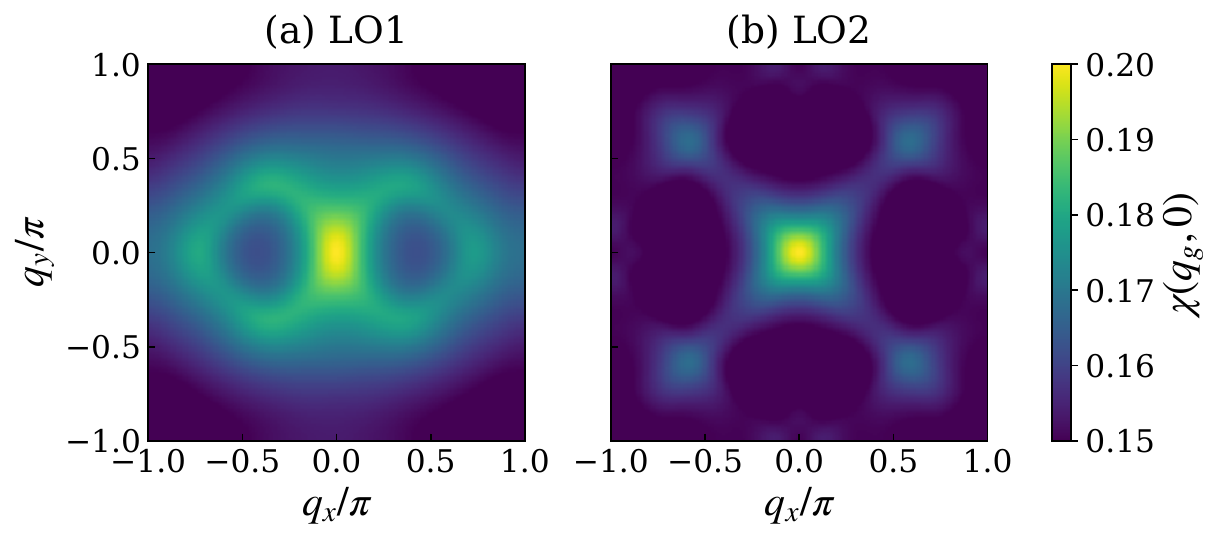}
 \caption{Projected static $G_0G$ susceptibility as a function of the pair-momentum
 shift $\bm q_g$ at $U/t=5$ and $T/t=0.1$. The LO1 saddle (left)
 has $(\mu/t,h/t)=(1.5,1.0)$ and the LO2 saddle (right) has
 $(\mu/t,h/t)=(3,1.5)$. Both maxima occur at $\bm q_g=0$.}
 \label{fig:pair-feedback}
\end{figure}

In the pseudogap approximation, the amplitude in this channel satisfies
\begin{equation}
 -\Delta^2=\frac{1}{S_R}\sum_{\mathcal P}
 \langle\tilde R|\boldsymbol t(\mathcal P)|\tilde R\rangle.
 \label{eq:pair-amplitude-main}
\end{equation}
This yields the BdG self-energies
\begin{align}
 \Sigma_\uparrow^{\rm BdG}(K)
 &=-\Delta_R G_{0\downarrow}(-K)\Delta_R^\dagger,\nonumber\\
 \Sigma_\downarrow^{\rm BdG}(K)
 &=-\Delta_R^\dagger G_{0\uparrow}(-K)\Delta_R.
 \label{eq:pair-bcs-self-energy}
\end{align}
We calculate $G_\sigma$ from the optimized BdG
saddle and substitute it into Eq.~\eqref{eq:pair-feedback}, retaining gap
feedback without iterating the full matrix ladder.
The static kernel difference is then
\begin{equation}
 \kappa_R(\bm q_g,0)-\kappa_R(0,0)
 =\chi(0,0)-\chi(\bm q_g,0).
\end{equation}
At $U/t=5$ and $T/t=0.1$, the projected susceptibility peaks at
$\bm q_g=0$ for both LO states (Fig.~\ref{fig:pair-feedback}).
The unshifted ordering momenta thus minimize the static kernel in
this channel. The peak value agrees with the Thouless criterion
$\chi(0,0)=1/U$~\cite{Thouless1960}. Section~6 of the SM derives
the BdG self-energies and the spectral representation of the
projected susceptibility.

\section{LO2 as a superconducting square solid locked by the lattice}
\label{sec:lo2-square-solid}

Let the four condensate momenta be
$\vQ_{1,3}=\pm Q\hat{\bm{x}}$ and
$\vQ_{2,4}=\pm Q\hat{\bm{y}}$, and write
$\Delta_i\equiv\Delta_{\vQ_i}=|\Delta_i|\ee^{i\theta_i}$.
To determine how the four phases lock, we expand the grand potential
of the normal state at fixed $\mu,h$ in powers of the pairing field.
The coefficient of $|\Delta_{\bm q}|^2$ in the Ginzburg--Landau (GL)
expansion is $\alpha(\bm q)=U^{-1}-\chi_0(\bm q,0)$, where $\chi_0$
is the bare pair susceptibility. The four symmetry-related minima
of $\alpha(\bm q)$ select the ordering momenta.
Writing $\alpha=\alpha(\vQ_i)$, we obtain to
fourth order
\begin{align}
 \delta\Omega_{\rm GL}={}&\alpha\sum_{i=1}^{4}|\Delta_i|^2
 +\frac{\Pi^{(a)}}{2}\sum_{i=1}^{4}|\Delta_i|^4\nonumber\\
 &+\Pi^{(b)}\left(|\Delta_1|^2|\Delta_3|^2
              +|\Delta_2|^2|\Delta_4|^2\right)\nonumber\\
 &+\Pi^{(c)}\sum_{i=1,3}\sum_{j=2,4}|\Delta_i|^2|\Delta_j|^2\nonumber\\
 &+2\Pi^{(b3)}\left(\bar\Delta_1\bar\Delta_3
              \Delta_2\Delta_4+\mathrm{H.c.}\right),
 \label{eq:glfinal}
\end{align}
where $\Pi^{(b)}=\Pi^{(b1)}+\Pi^{(b2)}$ and
$\Pi^{(c)}=\Pi^{(c1)}+\Pi^{(c2)}$. Only the last term depends on the phases. For
equal amplitudes it gives
\begin{equation}
 \delta\Omega_{\rm lock}=4\Pi^{(b3)}\Delta^4
 \cos(\theta_2+\theta_4-\theta_1-\theta_3).
 \label{eq:gllock}
\end{equation}
We find $\Pi^{(b3)}<0$ over most of the LO region, including the
LO2 sector of the bare GL diagram. This sign favors
\begin{equation}
 \theta_1+\theta_3=\theta_2+\theta_4\pmod{2\pi}.
 \label{eq:phaselock}
\end{equation}
We decompose the phase variables as
\begin{equation}
 \begin{aligned}
 \theta_1&=\theta_x+\phi_x,& \theta_3&=\theta_x-\phi_x,\\
 \theta_2&=\theta_y+\phi_y,& \theta_4&=\theta_y-\phi_y,
 \end{aligned}
 \label{eq:phase-decomposition-1}
\end{equation}
so the locking energy is proportional to $\cos[2(\theta_x-\theta_y)]$.
Fluctuations of the relative phase are massive. At low energy we can
choose a common phase $\theta=\theta_x=\theta_y$, absorbing a possible
difference of $\pi$ into one of the phasons. This gives
\begin{equation}
 \begin{aligned}
 \theta_1&=\theta+\phi_x,& \theta_3&=\theta-\phi_x,\\
 \theta_2&=\theta+\phi_y,& \theta_4&=\theta-\phi_y.
 \end{aligned}
 \label{eq:phase-decomposition}
\end{equation}
Here the common superfluid phase is $\theta$, while the two translational
phasons are $\phi_x=Qu_x$ and $\phi_y=Qu_y$.
Equivalently,
\begin{equation}
 \Delta_{\pm Q\hat{\bm{x}}}=\Delta\ee^{i\theta\pm iQ u_x},\qquad
 \Delta_{\pm Q\hat{\bm{y}}}=\Delta\ee^{i\theta\pm iQ u_y}.
 \label{eq:phasefields}
\end{equation}
The simultaneous shift
$(\theta,\phi_x,\phi_y)\mapsto(\theta+\pi,\phi_x+\pi,\phi_y+\pi)$
leaves all four condensates unchanged. The order-parameter manifold
is therefore
\begin{equation}
 \mathcal M=[U(1)_\theta\times U(1)_{\phi_x}\times U(1)_{\phi_y}]
 /\mathbb Z_2 .
 \label{eq:order-manifold}
\end{equation}
The three gapless fields are the common phase $\theta$ and the two
phasons $\phi_x,\phi_y$, as expected for a modulated
superfluid~\cite{Samokhin2011}.

The modulation forms a square solid locked by the underlying lattice.
The lattice selects the orientation of the modulation, so a rotation
relative to its axes can cost energy. The harmonic energy density is
\begin{align}
 \mathcal H_{\mathrm{LO2}}={}&\frac{\rho_s}{2}(\bm\nabla\theta)^2
 +\frac{C_{11}}{2}\left[(\partial_xu_x)^2+(\partial_yu_y)^2\right]
 \nonumber\\
 &+C_{12}(\partial_xu_x)(\partial_yu_y)\nonumber\\
 &+\frac{C_{\rm shear}}{2}(\partial_yu_x+\partial_xu_y)^2
 \nonumber\\
 &+\frac{C_{\rm rot}}{2}(\partial_yu_x-\partial_xu_y)^2.
 \label{eq:elastic}
\end{align}
Here $C_{\rm shear}$ measures symmetric shear and $C_{\rm rot}$ measures
orientation locking.  A rigid infinitesimal rotation,
$u_x=-\omega y$, $u_y=\omega x$, has zero symmetric strain but energy
density $2C_{\rm rot}\omega^2$. Continuous rotational symmetry would
require $C_{\rm rot}=0$.
Stability requires $C_{11}>|C_{12}|$, $C_{\rm shear}>0$, and
$C_{\rm rot}>0$.

For comparison, LO1 contains only the condensates at $\pm Q\hat{\bm x}$,
or the symmetry-related pair along $y$.  With phases
$\theta_\pm=\theta\pm\phi$, its pairing field is
$\Delta_{\LOone}(\br)=2\Delta\ee^{i\theta(\br)}
\cos[Qx+\phi(\br)]$.
It has one superfluid Goldstone field $\theta$ and a single translational
phason $\phi=Qu$.
The lattice fixes the stripe orientation, and the stiffnesses parallel
and perpendicular to the stripes need not coincide.
For modulation along $x$, the harmonic energy density is
\begin{equation}
 \mathcal H_{\mathrm{LO1}}
 =\frac12\sum_{i=x,y}\left[
 \rho_{s,i}(\partial_i\theta)^2+\kappa_i Q^2(\partial_i u)^2\right].
 \label{eq:elastic-lo1}
\end{equation}
Here $\rho_{s,i}$ and $\kappa_i$ are the directional superfluid and phason
stiffnesses, respectively.  Since $\phi=Qu$, the coefficient $\kappa_i Q^2$
is the corresponding displacement stiffness.

We obtain the stiffnesses in Eq.~\eqref{eq:elastic} from the linear
response of the equilibrium BdG state to uniform phase twists at
fixed densities~\cite{ScalapinoWhiteZhang1993,LiangVanhalaPeotta2017}.
For uniform gradients of the phasons $\phi_j$,
$A_{ij}=\partial_i\phi_j=Q\partial_i u_j$, the elastic response tensor is
\begin{equation}
 \kappa^{(\phi)}_{ij,kl}=
 \left.\frac{d^2 F}{d A_{ij}\,d A_{kl}}\right|_{A=0}.
 \label{eq:linear-response}
\end{equation}
A uniform gradient of $\theta$ gives the analogous response $\rho_s$.
For two gradient components $X,Y$, differentiating the gap and density
equations at the saddle gives the total curvature
\begin{equation}
 \mathcal K_{XY}
 =\Omega_{XY}-\sum_{a,b}\Omega_{X\lambda_a}
 \bigl[(\Omega_{\bm\lambda\bm\lambda})^{-1}\bigr]_{ab}
 \Omega_{\lambda_bY}.
 \label{eq:schur}
\end{equation}
Subscripts on $\Omega$ denote partial derivatives. The relaxed variables
$\bm\lambda$ comprise the independent amplitudes and the two chemical
potentials that enforce the density constraints. We project out the
three Goldstone modes before inverting the relaxation matrix.
At the real saddle the massive relative phase decouples from the
gradients to linear order. Multiplying the phason curvatures by $Q^2$
gives the displacement moduli in Eq.~\eqref{eq:elastic}.
The Hartree term is constant under these fixed-density twists.
The SM details the GL expansion and phase selection (Sec.~5,
Fig.~S2) and derives the fixed-density stiffnesses of LO1 and LO2
(Sec.~7).

\section{Fractional defects and melting}

Around a defect, define
\begin{align}
 \oint d\theta&=2\pi n_\theta,\qquad
 Q\oint d u_x=2\pi n_x,\nonumber\\
 Q\oint d u_y&=2\pi n_y.
\end{align}
Equation~\eqref{eq:phase-decomposition} gives the winding of each microscopic
condensate component,
\begin{align}
 N_1&=n_\theta+n_x, &N_3&=n_\theta-n_x,\nonumber\\
 N_2&=n_\theta+n_y, &N_4&=n_\theta-n_y.
 \label{eq:component-windings}
\end{align}
Single-valuedness requires every $N_i$ to be an integer, or equivalently
\begin{equation}
 n_\theta\pm n_x\in\mathbb Z,\qquad
 n_\theta\pm n_y\in\mathbb Z.
 \label{eq:constraint}
\end{equation}
Besides a full vortex $(1,0,0)$ and the full
dislocations $(0,1,0)$ and $(0,0,1)$, Eq.~\eqref{eq:constraint} permits
\begin{equation}
 (n_\theta,n_x,n_y)=
 \left(\frac{1}{2},\frac{s_x}{2},\frac{s_y}{2}\right),
 \qquad s_x,s_y=\pm1.
 \label{eq:fractional}
\end{equation}
The fractional defect binds a half vortex to a half-period PDW
dislocation along each modulation axis. A half winding of $\phi_\alpha$
changes the CDW phase $2\phi_\alpha$ by $\pm2\pi$ and thus corresponds
to a single CDW dislocation in the terminology of
Ref.~\cite{HueckerWang2026}.
The simultaneous half windings express the $\mathbb Z_2$
identification in Eq.~\eqref{eq:order-manifold}. The proposed defect
$(1/2,1/2,0)$ gives $N_2=N_4=1/2$, violating the single-valuedness
condition in Eq.~\eqref{eq:constraint}.
The defect assignment in Eq.~(15) of Ref.~\cite{HueckerWang2026}
was corrected in the published erratum~\cite{HueckerWangErratum2026},
in agreement with the single-valuedness condition derived here.\footnote{%
We pointed out the single-valuedness issue in the original defect
assignment in correspondence with E.~Huecker.}    

The same phase decomposition identifies the vestigial orders that can survive
partial melting.  The induced checkerboard charge-density waves are
\begin{equation}
 \rho_{2Q,x}\sim\Delta_{Q\hat x}\bar\Delta_{-Q\hat x}
 \sim\ee^{2i\phi_x},\qquad
 \rho_{2Q,y}\sim\ee^{2i\phi_y},
 \label{eq:cdworder}
\end{equation}
whereas the uniform charge-$4e$ fields are
\begin{equation}
 \Psi_{4e,x}\sim\Delta_{Q\hat x}\Delta_{-Q\hat x}
 \sim\ee^{2i\theta},\qquad
 \Psi_{4e,y}\sim\ee^{2i\theta}.
 \label{eq:charge4e}
\end{equation}
Full dislocations disorder the phasons $\phi_x,\phi_y$ and destroy
both the PDW and its induced CDW while leaving $\theta$ unwound.
Full vortices disorder $\theta$ while preserving the CDW phases.

For a defect with logarithmic energy $A\ln(L/a)$, the dilute-defect estimate
for unbinding is $T=A/2$ 
\cite{KosterlitzThouless1973,NelsonHalperin1979,Young1979}.
Minimizing the full elastic energy gives the pure-dislocation coefficient
\begin{align}
 A_{\rm dis}=\frac{\pi\mathcal N}
 {Q^2\sqrt{C_{11}B[(C_{11}+B)^2-(C_{12}+D)^2]}}.
 \label{eq:adis-locked}
\end{align}
Here $B=C_{\rm shear}+C_{\rm rot}$, $D=C_{\rm shear}-C_{\rm rot}$, and
$\mathcal N=B(C_{11}^2-C_{12}^2)+C_{11}(B^2-D^2)$.
The $C_{\rm rot}=0$ limit reproduces the square-solid result of
Ref.~\cite{GrampelPodolsky2026}.
Fourfold rotation and reflection symmetry imply
$A_{\rm el}(n_x,n_y)=A_{\rm dis}(n_x^2+n_y^2)$.
Consequently the two half dislocations contribute $A_{\rm dis}/2$,
and the relevant coefficients are
\begin{align}
 A_v&=\pi\rho_s,\nonumber\\
 A_{(n_\theta,n_x,n_y)}
 &=\pi\rho_s n_\theta^2+A_{\rm dis}(n_x^2+n_y^2),\nonumber\\
 A_{1/2}&=\frac{\pi\rho_s}{4}+\frac{A_{\rm dis}}{2}.
 \label{eq:defectenergies}
\end{align}
The general expression in the second line gives $A_{\rm dis}$ for
$(0,1,0)$ and $A_{1/2}$ for the composite in Eq.~\eqref{eq:fractional}.

The bare LO2 unbinding scales are
\begin{align}
 T_v&=\frac{\pi\rho_s}{2},\qquad
 T_{\mathrm{dis}}=\frac{A_{\rm dis}}{2},\nonumber\\
 T_{1/2}&=\frac{\pi\rho_s}{8}+\frac{A_{\rm dis}}{4}.
 \label{eq:defectscales}
\end{align}
Following Berg \emph{et al.}~\cite{BergFradkinKivelson2009}, we
compare the three bare scales to identify the first defect to
proliferate. The boundary between dislocation-first and composite
melting occurs at
\begin{equation}
 T_{\mathrm{dis}}=T_{1/2}
 \quad\Longleftrightarrow\quad
 A_{\rm dis}=\frac{\pi\rho_s}{2}.
 \label{eq:mc-boundary}
\end{equation}

Let $r=A_{\rm dis}/(\pi\rho_s)$. For $r<1/2$, full dislocations
have the lowest scale and allow the sequence
\begin{equation}
 \LOtwo\ \mathrm{PDW}\longrightarrow
 \mathrm{charge}\text{-}4e\ \mathrm{SC}\longrightarrow
 \mathrm{normal}.
 \label{eq:twostep}
\end{equation}
For $1/2<r<3/2$, the composite has the lowest scale and can disorder
both sectors at once. For $r>3/2$, full vortices lead, leaving
a checkerboard CDW.

For LO1, the anisotropic Hamiltonian in Eq.~\eqref{eq:elastic-lo1} gives
the effective phase stiffnesses
\begin{equation}
 \rho_{\rm eff}=\sqrt{\rho_{s,x}\rho_{s,y}},\qquad
 \kappa_{\rm eff}=\sqrt{\kappa_x\kappa_y}.
 \label{eq:lo1-effective-stiffness}
\end{equation}
The corresponding bare defect scales are
\begin{align}
 T_v^{\rm LO1}&=\frac{\pi\rho_{\rm eff}}{2},\qquad
 T_{\rm dis}^{\rm LO1}=\frac{\pi\kappa_{\rm eff}}{2},\nonumber\\
 T_{1/2}^{\rm LO1}&=\frac{\pi(\rho_{\rm eff}+\kappa_{\rm eff})}{8}.
 \label{eq:lo1-defect-scales}
\end{align}
In LO1, the composite has the lowest unbinding scale for
$1/3<\kappa_{\rm eff}/\rho_{\rm eff}<3$. Full dislocations unbind first
below this range and full vortices above it.
An LO1 half vortex binds only one half dislocation. Requiring
a second one in LO2 raises the composite energy at fixed stiffnesses,
making it easier for full dislocations to proliferate first.

The hatching in Fig.~\ref{fig:phase} indicates the melting routes
inferred from the BdG stiffnesses at $T/t=0.04$. Full dislocations
have the lowest bare unbinding scale in the two purple-hatched LO2
pockets. In the broad central LO2 region, the composite has the lowest
scale, favoring joint melting. The blue bands near half filling lie in LO1, where
$\kappa_{\rm eff}/\rho_{\rm eff}>3$ favors a stripe CDW upon
heating. Sections~8.1--8.3 and 8.5 of the SM derive the LO2
dislocation energy in real and momentum space and compare the
defect scales for LO2 and LO1.

\subsection{Dislocation energy and charge-\texorpdfstring{$4e$}{4e} order at low density}

At low filling the single-particle dispersion near the band minimum
is nearly isotropic. In the isotropic limit, the bare quadratic GL
coefficient $\alpha(\bm q)$ defined in Sec.~\ref{sec:lo2-square-solid}
is minimized on a ring of radius $Q$. At $Q\hat{\bm x}$ we define
its radial and tangential curvatures as
\begin{equation}
 K_\parallel=\left.\frac{\partial^2\alpha}{\partial q_x^2}\right|_{Q\hat{\bm x}},
 \qquad
 K_\perp=\left.\frac{\partial^2\alpha}{\partial q_y^2}\right|_{Q\hat{\bm x}}.
 \label{eq:gl-curvatures}
\end{equation}
A radial displacement changes $|\bm q|$ to first order.
A tangential displacement changes it by only $(\delta q_y)^2/(2Q)$
to leading order. The isotropic kernel therefore rises quadratically
along the radius and quartically along the tangent. Weak lattice
anisotropy lifts this angular degeneracy. In the dilute LO2 pocket
we find $K_\perp/K_\parallel\simeq0.04$--$0.09$.

The four condensates respond differently to the two types of twist.
Their local wave vectors shift by $\bm\nabla\theta\pm\bm\nabla\phi_j$
for $j=x,y$. A transverse phason gradient $\partial_y\phi_x$ shifts
only the momenta $\pm Q\hat{\bm x}$, tangentially in opposite directions.
A common phase gradient $\partial_y\theta$ shifts these two momenta
tangentially and $\pm Q\hat{\bm y}$ radially. Any common phase twist
therefore has a radial component for at least one pair of condensates.
The mixed terms cancel when we sum over opposite momenta.
Matching the quadratic GL energy to Eq.~\eqref{eq:elastic}
at order $\Delta^2$ gives $C_{12}=D=0$ and
\begin{align}
 \rho_s&=2\Delta^2(K_\parallel+K_\perp),\nonumber\\
 C_{11}/Q^2&=2\Delta^2 K_\parallel,\qquad
 B/Q^2=2\Delta^2 K_\perp .
 \label{eq:gl-stiffnesses}
\end{align}
A dislocation can spread its phase gradient over a longer distance
along the stiff direction. Rescaling the two axes leaves its winding
unchanged and gives the geometric mean of the two stiffnesses,
$A_{\rm dis}=\pi\sqrt{C_{11}B}/Q^2$, also obtained directly from
Eq.~\eqref{eq:adis-locked}. Hence
\begin{equation}
 \frac{A_{\rm dis}}{\pi\rho_s}
 =\frac{\sqrt{K_\parallel K_\perp}}{K_\parallel+K_\perp}
 \leq\frac12 .
 \label{eq:dilute-gl}
\end{equation}
Near the isotropic limit the ratio falls as
$\sqrt{K_\perp/K_\parallel}$, while the radial curvature sustains
$\rho_s\simeq2\Delta^2 K_\parallel$. Even in this limit, the half
vortex contributes $\pi\rho_s/4$ to the logarithmic energy coefficient
of the composite defect. Dislocations can then proliferate along both
axes while $\ee^{2i\theta}$ retains quasi-long-range order.
This gives a simple physical picture of how charge-$4e$ superconductivity
can survive the loss of translational order at low density.
Section~8.4 of the SM derives Eq.~\eqref{eq:dilute-gl} and illustrates
the two twists and the variation of $K_\perp/K_\parallel$ across
the dilute LO2 pocket in Fig.~S3.

\subsection{Critical exponents of the phase model}

The large disparity between $K_\parallel$ and $K_\perp$ lowers the
energy of a dislocation relative to that of a vortex. To study how
this energy ratio controls
melting, we use a phase model with independently tunable superfluid
and phason stiffnesses. The two phasons $\phi_x,\phi_y$ have the same
isotropic stiffness $\kappa_\phi$, giving the long-wavelength
Hamiltonian
\begin{equation}
 \mathcal H=\frac{\rho_s}{2}(\bm\nabla\theta)^2
 +\frac{\kappa_\phi}{2}
 \left[(\bm\nabla\phi_x)^2+(\bm\nabla\phi_y)^2\right].
 \label{eq:isotropic}
\end{equation}
This form follows from Eq.~\eqref{eq:elastic} for
$C_{11}=Q^2\kappa_\phi$, $C_{12}=0$, and
$C_{\rm shear}=C_{\rm rot}=Q^2\kappa_\phi/2$.

We define $\eta_{4e}$ and $\eta_{\rm CDW}$ by the long-distance correlations of the
charge-$4e$ and CDW fields, respectively:
\begin{align*}
 \langle\Psi_{4e,\alpha}(\br)\Psi_{4e,\alpha}^{*}(0)\rangle
 &\sim r^{-\eta_{4e}},\\
 \langle\rho_{2Q,\alpha}(\br)\rho_{2Q,\alpha}^{*}(0)\rangle
 &\sim r^{-\eta_{\rm CDW}},
\end{align*}
where $\alpha=x,y$ and square symmetry makes the exponents independent of
direction.  By Eqs.~\eqref{eq:charge4e} and~\eqref{eq:cdworder}, these
measured fields are second harmonics of $\theta$ and $\phi_\alpha$.
For a Gaussian phase field of stiffness $\rho$, the power-law correlator is
$\langle\ee^{ip\varphi(\bm r)}\ee^{-ip\varphi(0)}\rangle\sim
r^{-p^2T/2\pi\rho}$; setting $p=2$ then yields
\begin{equation}
 \eta_{4e}=\frac{2T}{\pi\rho_s},\qquad
 \eta_{\rm CDW}=\frac{2T}{\pi\kappa_\phi}.
 \label{eq:etagauss}
\end{equation}
A defect $(n_\theta,n_x,n_y)$ costs
$A\ln(L/a)$ with
$A=\pi\rho_s n_\theta^2+\pi\kappa_\phi(n_x^2+n_y^2)$, which reproduces
Eq.~\eqref{eq:defectenergies} in this limit.  Its fugacity is marginal
when $A=2T$, and eliminating the stiffnesses with
Eq.~\eqref{eq:etagauss} gives a single condition,
\begin{equation}
 \frac{n_\theta^2}{\eta_{4e}}
 +\frac{n_x^2+n_y^2}{\eta_{\rm CDW}}=1.
 \label{eq:marginality}
\end{equation}

Equation~\eqref{eq:marginality} constrains the exponents at each transition.
A full vortex $(1,0,0)$ gives $\eta_{4e}=1$ and a full dislocation
$(0,1,0)$ gives $\eta_{\rm CDW}=1$. In both cases the second harmonic
multiplies the elementary exponent $1/4$ by $p^2=4$.
For the fractional composite $(\tfrac12,\tfrac{s_x}{2},\tfrac{s_y}{2})$,
each of the three half windings contributes a factor of $(1/2)^2$
to the marginality condition, giving
\begin{equation}
 \frac{1}{4\eta_{4e}}+\frac{1}{2\eta_{\rm CDW}}=1.
 \label{eq:mc-composite-condition}
\end{equation}
Joint melting fixes this combination of the two exponents. If they
are equal, their common value is $3/4$.

After dislocations proliferate, the remaining charge-$4e$ field
has phase $2\theta$. An elementary vortex of this field gives
$\eta_{4e}=1/4$. If full vortices proliferate first, an elementary
$2\pi$ winding of the remaining CDW phase $2\phi_\alpha$ gives
$\eta_{\rm CDW}=1/4$.

\section{Monte Carlo test of the melting routes}

\begin{figure*}[t]
 \centering
 \includegraphics[width=0.96\textwidth]{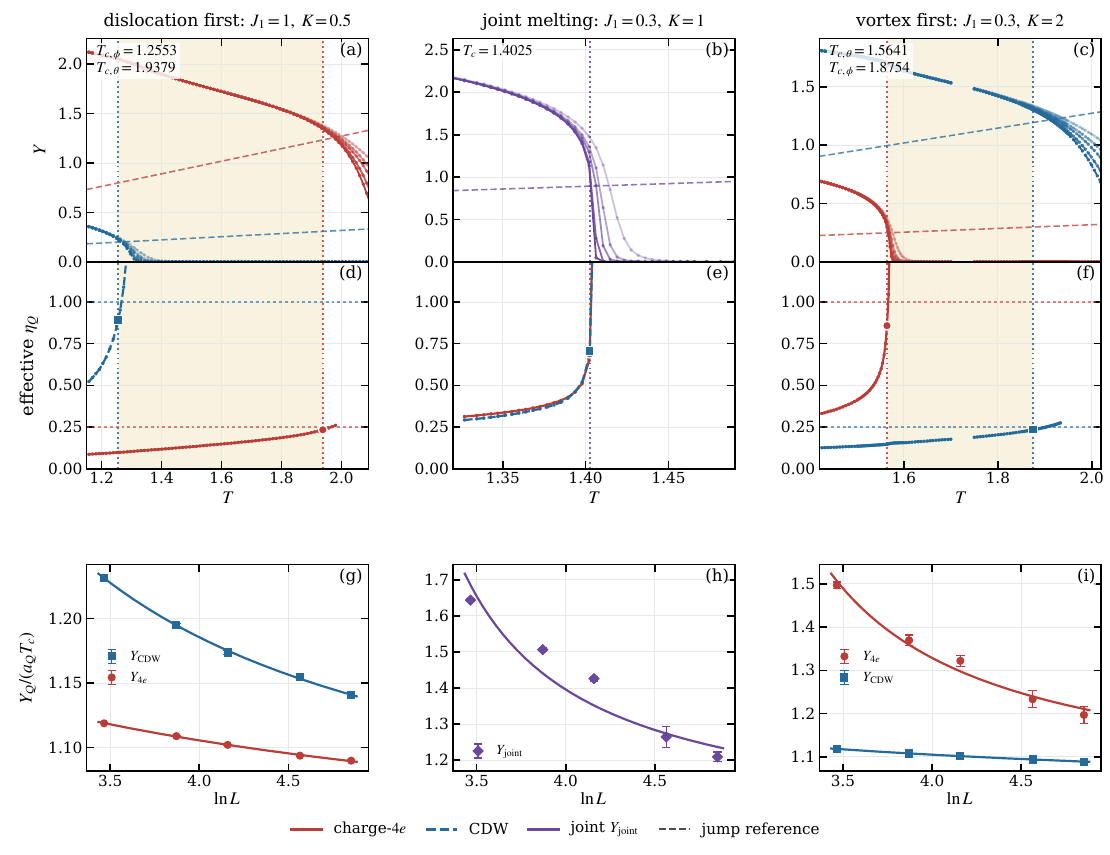}
 \caption{Monte Carlo results for the three melting routes of
 Eq.~\eqref{eq:mcmodel}, with $J_0=0.5$ and $V\to\infty$.
 All columns use $L=32,48,64,96,128$. Darker curves correspond to
 larger $L$. Panels (a)--(c) show the charge-$4e$ modulus $Y_{4e}$
 (red), the CDW modulus $Y_{\rm CDW}$ (blue), or the joint modulus
 $Y_{\rm joint}=Y_{4e}+2Y_{\rm CDW}$ (purple).
 Dashed lines show the universal jump predicted for each defect type.
 Dotted vertical lines mark the transition temperatures obtained
 from the leading Weber--Minnhagen fits.
 Panels (d)--(f) show the effective exponents $\eta_{4e}$ (red) and
 $\eta_{\rm CDW}$ (blue), obtained from $\eta_Q=-2\,d\ln m_Q/d\ln L$.
 Circles and squares mark their respective values at the transition
 temperatures. Horizontal lines indicate the predicted critical exponents.
 Panels (g)--(i) show the measured moduli with error bars at these
 temperatures, normalized by $a_{\mathcal Q}T_c$ and plotted against
 $\ln L$. Solid curves show the fits to Eq.~\eqref{eq:mc-wm}.
 Pale yellow intervals mark the intermediate charge-$4e$ regime on the
 left and the CDW regime on the right.}
 \label{fig:mc}
\end{figure*}

To test how the three melting routes emerge when defects renormalize
the stiffnesses, we simulate a lattice phase model with independently
tunable couplings. We freeze the amplitudes and
retain the four condensate phases $\theta_i^{\sigma\alpha}$
($\sigma=\pm1$, $\alpha=x,y$) on a square lattice.
For example, $\theta_i^{+x}$ denotes the phase of the local order-parameter
component $\Delta_{\vQ_1}(\br_i)$ at lattice site $i$, where
$\vQ_1=Q\hat{\bm x}$.  The minimal model
consistent with the symmetry of Eq.~\eqref{eq:glfinal} is
\begingroup
\setlength{\multlinegap}{0pt}
\begin{multline}
 H=-\sum_{\langle ij\rangle,\alpha}\Bigl[
 J_0\sum_\sigma\cos(\theta_i^{\sigma\alpha}-\theta_j^{\sigma\alpha})
 +J_1\cos(\theta_i^{S\alpha}-\theta_j^{S\alpha})\\
 {}+K\cos(\theta_i^{D\alpha}-\theta_j^{D\alpha})\Bigr]
 -V\sum_i\cos(\theta_i^{Sx}-\theta_i^{Sy}),
 \label{eq:mcmodel}
\end{multline}
\endgroup
where $\theta^{S\alpha}=\theta^{+\alpha}+\theta^{-\alpha}$ and
$\theta^{D\alpha}=\theta^{+\alpha}-\theta^{-\alpha}$ are the superfluid and
translational combinations.  In the long-wavelength limit $J_1$ and $K$
tune the stiffnesses of the common phase $\theta$ and the phasons
$\phi_x,\phi_y$ in Eq.~\eqref{eq:elastic}, to which $J_0$ also contributes.  The $J_0$ term
enforces the compactness of each physical
phase and removes an accidental $\mathbb{Z}_2$ degeneracy of the composite
terms.  The $V$ term implements the phase locking of
Eq.~\eqref{eq:phaselock}. We work in the $V\to\infty$ limit, where the
constraint is imposed exactly and the three remaining coordinates are
precisely the $(\theta,\phi_x,\phi_y)$ of
Eq.~\eqref{eq:phase-decomposition}.

We measure the finite-size magnitudes of the charge-$4e$ and CDW fields,
\begin{equation}
 m_Q=\frac{1}{2}\sum_{\alpha=x,y}
 \left\langle\left|\frac{1}{L^2}\sum_i
 \ee^{i\theta_i^{Q,\alpha}}\right|\right\rangle,
 \label{eq:mcorder}
\end{equation}
where $Q=4e,{\rm CDW}$ labels the measured field.  The phases
$\theta_i^{4e,\alpha}\equiv\theta_i^{S\alpha}$ and
$\theta_i^{{\rm CDW},\alpha}\equiv\theta_i^{D\alpha}$ reduce to
$2\theta_i$ and $2\phi_{i,\alpha}$, respectively, in the constrained limit.
We obtain the second-moment correlation length $\xi_Q$ from the
structure factors at zero momentum and at the smallest nonzero
momentum~\cite{TuanLongNui2022,VietKawamura2009,DingGuoDeng2014}.
In a quasi-long-range-ordered sector $\xi_Q/L$ tends to a nonzero value,
whereas it decreases toward zero with increasing $L$ in a disordered sector.
At a critical point, $m_Q\propto L^{-\eta_Q/2}$. At each temperature
we extract the effective exponent $\eta_Q(T)$ by fitting $\ln m_Q$
as a function of $\ln L$. Equation~\eqref{eq:marginality} gives the
predicted critical exponents or, for joint melting, the relation
between them.

On the exact $V\to\infty$ manifold, we combine parallel
tempering~\cite{HukushimaNemoto1996} with local Metropolis updates and
Swendsen--Wang multicluster updates~\cite{SwendsenWang1987}.
The cluster updates use reflections about randomly chosen
axes~\cite{Wolff1989}.

The helicity modulus is the
free-energy response to a uniform phase
twist~\cite{FisherBarberJasnow1973}.  Along the lattice direction $\mu=x,y$,
each physical bond difference is shifted by
$-(\delta_\theta+\sigma\delta_{\phi_\alpha})$, where the $\delta_a$
are twists per bond and $a=\theta,\phi_x,\phi_y$.
Here $\sigma=+1$ and $-1$ label the condensates at $+\bm Q_\alpha$ and
$-\bm Q_\alpha$, respectively, whose phases are
$\theta_i^{\sigma\alpha}=\theta_i+\sigma\phi_{i,\alpha}$
($\bm Q_x=Q\hat{\bm x}$, $\bm Q_y=Q\hat{\bm y}$).
Thus $\delta_\theta$ twists both components equally, whereas
$\delta_{\phi_\alpha}$ twists them with opposite signs.  These twists preserve
the phase-locking constraint.  Let $H_\mu(\boldsymbol\delta)$ denote
Eq.~\eqref{eq:mcmodel} with these bond shifts.  The classical partition
function of the twisted phase model is
\begin{equation*}
 Z_\mu(\boldsymbol\delta)=
 \int_{\mathcal C}\mathcal D\theta\,
 \exp[-H_\mu(\boldsymbol\delta)/T],
\end{equation*}
where $\mathcal D\theta$ integrates over all condensate-phase configurations
and $\mathcal C$ imposes
$\theta_i^{Sx}=\theta_i^{Sy}\pmod{2\pi}$ at every site.
Here $\mu$ labels the spatial twist direction. The finite-lattice free energy is
$F_\mu(\boldsymbol\delta)=-T\ln Z_\mu(\boldsymbol\delta)$, and its curvature
defines the elementary phase stiffness:
\begin{align}
 \Upsilon_{a\mu}
 &=\frac{1}{L^2}
 \left.\frac{d^2F_\mu}{d\delta_a^2}\right|_{\boldsymbol\delta=0}
 \nonumber\\
 &=\frac{1}{L^2}\left[
 \langle H''_{a\mu}\rangle
 -\frac{\langle(H'_{a\mu})^2\rangle-\langle H'_{a\mu}\rangle^2}{T}
 \right],
 \label{eq:mc-helicity}
\end{align}
where $H'_{a\mu}=dH_\mu/d\delta_a$ and
$H''_{a\mu}=d^2H_\mu/d\delta_a^2$ are evaluated at zero twist.
The brackets denote thermal averages in the untwisted ensemble,
where symmetry gives $\langle H'_{a\mu}\rangle=0$.
The plotted composite-field moduli are
\begin{equation}
 \begin{aligned}
 Y_{4e}&=\frac18\sum_{\mu=x,y}\Upsilon_{\theta\mu},\\
 Y_{\rm CDW}&=\frac1{16}\sum_{\alpha,\mu=x,y}
 \Upsilon_{\phi_\alpha\mu}.
 \end{aligned}
 \label{eq:mc-composite-helicity}
\end{equation}
These factors combine symmetry averaging with the $1/4$ normalization
for the measured phases $\theta^S=2\theta$ and
$\theta^{D\alpha}=2\phi_\alpha$.

We use $T_{c,\theta}$ and $T_{c,\phi}$ for transitions that disorder the
common phase $\theta$ and phasons $\phi_x,\phi_y$, respectively.
We denote a joint transition by $T_c$.

We first determine each transition temperature from a least-squares
fit of the helicity modulus to the leading Weber--Minnhagen
finite-size form~\cite{WeberMinnhagen1988}, with the universal jump
set by the defect type~\cite{NelsonKosterlitz1977},
\begin{equation}
 Y_{\mathcal Q}(L,T_c)=a_{\mathcal Q}T_c
 \left[1+\frac{1}{2\ln L+C_{\mathcal Q}}\right],
 \label{eq:mc-wm}
\end{equation}
where $C_{\mathcal Q}$ is a nonuniversal fitting parameter. We interpolate
the measured moduli within their sampled temperature ranges and fit
$L=32,48,64,96,128$ with equal weight.
For either two-step route, the modulus of the sector that loses
order first has $a_{\mathcal Q}=1/(2\pi)$. At the upper transition,
the remaining sector has $a_{\mathcal Q}=2/\pi$. For joint melting
we use $Y_{\rm joint}=Y_{4e}+2Y_{\rm CDW}$ and $a_{\rm joint}=2/\pi$.
At each transition temperature obtained from the stiffness fit, we
fit $\ln m_Q=\mathrm{const}-\eta_Q\ln L/2$ for $Q=4e,{\rm CDW}$,
leaving both exponents free.

Figure~\ref{fig:mc} compares three distinct parameter choices. For
$(J_1,K)=(1,0.5)$, dislocation-first melting leaves an intermediate
charge-$4e$ regime. Equation~\eqref{eq:mc-wm} gives
$T_{c,\phi}\simeq1.2553$ and
$T_{c,\theta}\simeq1.9379$.
We find
$\eta_{\rm CDW}(T_{c,\phi})\simeq0.891$ and
$\eta_{4e}(T_{c,\theta})\simeq0.234$.
The corresponding theoretical values are $1$ and $1/4$.

For $(J_1,K)=(0.3,1)$, both sectors lose order at the same
temperature within our resolution for $L\leq128$. The joint modulus
gives $T_c\simeq1.4025$. At this temperature, we find
$(\eta_{4e},\eta_{\rm CDW})\simeq(0.689,0.705)$, giving
$1/(4\eta_{4e})+1/(2\eta_{\rm CDW})\simeq1.072$.

For $(J_1,K)=(0.3,2)$, full vortices proliferate first at
$T_{c,\theta}\simeq1.5641$, where $\eta_{4e}\simeq0.858$.
The intermediate CDW regime persists up to $T_{c,\phi}\simeq1.8754$.
At this upper transition, we find
$\eta_{\rm CDW}(T_{c,\phi})\simeq0.234$, close to $1/4$.

In Fig.~\ref{fig:mc}, translational order disappears first in the
left column and superconducting order disappears first in the right
column. Both disappear together in the middle column. Section~9 of the SM
describes the local and cluster updates, replica exchange, and the
sampling schedule for each parameter set.

\section{Discussion and conclusion}

Checkerboard pairing survives phase separation in three regions of
the phase diagram. The microscopic stiffnesses favor
joint melting of translational and superconducting order in the broad
central LO2 region. In the two smaller pockets, full dislocations can
melt the checkerboard first. The phase shifts they induce cancel in
the product of condensates at opposite momenta, allowing uniform
charge-$4e$ order to survive. Monte Carlo simulations of the phase
model exhibit both routes and a third in which a charge-density wave
survives the loss of superconductivity.

At low density, the nearly isotropic pair dispersion makes it easy
to change the direction of a pairing momentum, lowering the cost of
dislocations. A twist of the common phase $\theta$ remains costly
because the two perpendicular modulations force at least one pairing
momentum to change in magnitude. This separation of energy scales
makes the dilute checkerboard a natural setting for uniform
charge-$4e$ superconductivity.

\begin{acknowledgments}
This work was supported by the Innovation Program 
for Quantum Science and Technology (Grant No. 2021ZD0301904). 
\end{acknowledgments}

\bibliography{lo2_prb}

\end{document}


\title{Supplemental Material for ``Defect-Mediated Melting and
Charge-\texorpdfstring{$4e$}{4e}
Superconductivity of a Checkerboard Larkin--Ovchinnikov State''}
\author{%
Pengyi Chen,$^{1,2,3}$
Kaichao Zhang,$^{1,2,3}$
Junru Wu,$^{1,2,3}$
Lin Sun,$^{2,3}$
Chuping Li,$^{1,2,3}$\\
Yuxuan Wu,$^{1,2,3}$
Dingli Yuan,$^{1,2,3}$
Zhiqiang Wang,$^{1,2,3}$
and Qijin Chen$^{1,2,3,}$\thanks{Corresponding author:
\href{mailto:qjc@ustc.edu.cn}{qjc@ustc.edu.cn}}
\\[1.2ex]
\normalsize
 $^{1}$Hefei National Research Center for Physical Sciences at the Microscale,\\
 \normalsize
 School of Physical Sciences, University of Science and Technology of China,\\
 \normalsize
 Hefei, Anhui 230026, China\\
\normalsize
 $^{2}$Shanghai Research Center for Quantum Science and CAS Center for\\
 \normalsize
 Excellence in Quantum Information and Quantum Physics,\\
 \normalsize
 University of Science and Technology of China, Shanghai 201315, China\\
\normalsize
 $^{3}$Hefei National Laboratory, University of Science and\\
 \normalsize
 Technology of China, Hefei 230088, China%
}
\date{}
\maketitle

We use the same unit-volume convention as the main text and denote the
grand potential and Helmholtz free energy by $\Omega$ and $F$, respectively.
Throughout this Supplemental Material, $\sum_{\vk}$ denotes the normalized
average over the Brillouin zone,
$\sum_{\vk}\equiv\int_{\rm BZ}d^2k/(2\pi)^2$, with $\sum_{\vk}1=1$.
Four-momentum sums $\sum_K=T\sum_{\omega_n}\sum_{\vk}$ and
$\sum_{\mathcal P}=T\sum_{\Omega_\ell}\sum_{\bm q_g}$ include the
Matsubara factor $T$.

\section{Momentum-space spinor for the unidirectional LO state}

For the LO1 order parameter
$\Delta(\bm r)=\Delta\ee^{iQx}+\Delta\ee^{-iQx}$, let
$\vQ=Q\hat{\bm{x}}$.  Successive pairing events with momenta
$+\vQ$ and $-\vQ$ couple a chain of alternating spin-down holes and
spin-up particles.  We retain $n_{\mathrm{dim}}$ modes of each type.
The resulting $2n_{\mathrm{dim}}$-component spinor is
\begin{align}
 \Psi_{\vk,2i-1}&=
 c^\dagger_{(3-2i)\vQ-\vk,\downarrow},\nonumber\\
 \Psi_{\vk,2i}&=c_{\vk+2(i-1)\vQ,\uparrow},
 \qquad i=1,\ldots,n_{\mathrm{dim}}.
 \label{eq:lo1-spinor}
\end{align}
For example, its first entries are
\begin{equation}
 \Psi_{\vk}=
 \bigl(c^\dagger_{\vQ-\vk,\downarrow},
 c_{\vk,\uparrow},
 c^\dagger_{-\vQ-\vk,\downarrow},
 c_{\vk+2\vQ,\uparrow},\ldots\bigr)^{\mathsf T}.
 \label{eq:lo1-spinor-expanded}
\end{equation}
The momentum $\vk$ spans the full Brillouin zone. At each cutoff,
the basis contains equal numbers of particle and hole components.

Taking the band bottom as the energy zero, we write
$\xi_{\vk\sigma}=4t-2t(\cos k_x+\cos k_y)-\mu_\sigma$.  The nonzero
matrix elements are
\begin{align}
 \mathcal H_{2i-1,2i-1}(\vk)
   &=-\xi_{(3-2i)\vQ-\vk,\downarrow},\nonumber\\
 \mathcal H_{2i,2i}(\vk)
   &=\xi_{\vk+2(i-1)\vQ,\uparrow},\nonumber\\
 \mathcal H_{j,j+1}(\vk)&=\mathcal H_{j+1,j}(\vk)=\Delta,
 \quad j=1,\ldots,2n_{\mathrm{dim}}-1.
 \label{eq:lo1-bdg}
\end{align}
Entries $(2i-1,2i)$ have pair momentum $+\vQ$,
while entries $(2i,2i+1)$ have pair momentum $-\vQ$.
The BdG matrix is therefore real, symmetric, and tridiagonal.

In this finite-chain truncation the LO1 grand potential is
\begin{align}
 \Omega_{n_{\mathrm{dim}}}^{\rm LO1}=\frac{1}{n_{\mathrm{dim}}}\bigg\{&\sum_{\vk}
 \bigg[n_{\mathrm{dim}}\xi_{\vk\downarrow}
 -T\sum_{\ell=1}^{2n_{\mathrm{dim}}}\ln\bigl(1+\ee^{-E_{\vk\ell}/T}\bigr)\bigg]
 \nonumber\\
 &+\frac{2n_{\mathrm{dim}}-1}{U}\Delta^2\bigg\}.
 \label{eq:lo1-grand-potential}
\end{align}
The $n_{\mathrm{dim}}\xi_\downarrow$ term restores the hole-sector normal-ordering
constant, and division by $n_{\mathrm{dim}}$ removes the repeated copies of either
physical species.  The pairing term tends to $2\Delta^2/U$ as
$n_{\mathrm{dim}}\to\infty$, one contribution for each of the $\pm\vQ$ condensates.
If $E_{\vk\ell}$ and $U_{j\ell}(\vk)$ are the eigenvalues and normalized
eigenvectors of the LO1 BdG matrix, the spin densities are
\begin{align}
 n_\uparrow&=\frac{1}{n_{\mathrm{dim}}}\sum_{\vk,\ell}
 f(E_{\vk\ell})\sum_{i=1}^{n_{\mathrm{dim}}}
 |U_{2i,\ell}(\vk)|^2,
 \nonumber\\
 n_\downarrow&=\frac{1}{n_{\mathrm{dim}}}\sum_{\vk,\ell}
 f(-E_{\vk\ell})\sum_{i=1}^{n_{\mathrm{dim}}}
 |U_{2i-1,\ell}(\vk)|^2,
 \label{eq:lo1-densities}
\end{align}
where $f(E)=1/(\ee^{E/T}+1)$ is the Fermi distribution.

\section{Momentum-space spinor for the checkerboard LO state}

We now specify the momentum convention for the checkerboard (LO2) state.
The undistorted pairing field has four
Fourier components at $\pm Q\hat{\bm{x}}$ and $\pm Q\hat{\bm{y}}$.  Repeated
pair scattering generates a square lattice of momentum labels
$(x,y)$, where $x,y=0,\ldots,L-1$ and $L=2n_{\mathrm{dim}}$.  The half-integer offsets
and shifted momenta are
\begin{equation}
 s_x=x-n_{\mathrm{dim}}+\tfrac12,\qquad s_y=y-n_{\mathrm{dim}}+\tfrac12,
 \qquad \bm{p}_{xy}(\vk)=\vk+s_xQ\hat{\bm{x}}+s_yQ\hat{\bm{y}}.
 \label{eq:s-offsets}
\end{equation}
The Nambu spinor has $4n_{\mathrm{dim}}^2$ entries, indexed by
\begin{equation}
 v(x,y)=Lx+y+1.
 \label{eq:spinor-index}
\end{equation}
The parity of $x+y$ determines the particle or hole character of each entry,
\begin{equation}
 \Psi_{\vk,v(x,y)}=\begin{cases}
 c_{\bm{p}_{xy}(\vk),\uparrow},&x+y\text{ even},\\
 c^\dagger_{-\bm{p}_{xy}(\vk),\downarrow},&x+y\text{ odd}.
 \end{cases}
 \label{eq:spinor}
\end{equation}
There are $2n^2_{\mathrm{dim}}$ entries of each type.

The diagonal BdG entries are
\begin{equation}
 \mathcal H_{vv}(\vk)=\begin{cases}
 \xi_{\bm{p}_{xy}(\vk),\uparrow},&x+y\text{ even},\\
 -\xi_{-\bm{p}_{xy}(\vk),\downarrow},&x+y\text{ odd}.
 \end{cases}
 \label{eq:bdg-diagonal}
\end{equation}
An even site $(x,y)$ is coupled only to odd sites at distance one in the $(x,y)$ plane.
For an even site $v$ and a neighboring odd site $w$, their particle and hole
momenta add to
\begin{equation}
 \bm{p}_{v}+( -\bm{p}_{w})
 =(x_v-x_w)Q\hat{\bm{x}}+(y_v-y_w)Q\hat{\bm{y}}
 \in\{\pm Q\hat{\bm{x}},\pm Q\hat{\bm{y}}\}.
 \label{eq:pair-momentum}
\end{equation}
Thus $\mathcal H_{vw}=\Delta_{\bm{p}_v-\bm{p}_w}$ in the particle row and
$\mathcal H_{wv}=\mathcal H_{vw}^{*}$. We use open boundaries on the
truncated grid. For the checkerboard state the four Fourier amplitudes obey
$\Delta_{Q\hat{\bm x}}=\Delta_{Q\hat{\bm y}}
=\Delta_{-Q\hat{\bm x}}=\Delta_{-Q\hat{\bm y}}=\Delta$.

The spinor contains repeated copies of the physical fermion modes.  Let
$N_h=2n_{\mathrm{dim}}^2$ be the number of hole sites and
$N_e=4n_{\mathrm{dim}}(2n_{\mathrm{dim}}-1)$ the number of
undirected nearest-neighbor grid edges.  With the normalization appropriate
to this truncation, the grand potential is
\begin{align}
 \Omega_{n_{\mathrm{dim}}}^{\rm LO2}=\frac{1}{N_h}\bigg\{&\sum_{\vk}
 \bigg[N_h\xi_{\vk\downarrow}
 -T\sum_{\ell=1}^{4n_{\mathrm{dim}}^2}
 \ln\bigl(1+\ee^{-E_{\vk\ell}/T}\bigr)\bigg]
 \nonumber\\
 &+\frac{N_e}{4U}\sum_{a=1}^{4}|\Delta_a|^2\bigg\}.
 \label{eq:omega-grid}
\end{align}
The $\xi_\downarrow$ term restores the normal-ordering constant of the hole
sector. By periodicity, shifting the integration variable leaves the
Brillouin-zone integral unchanged. The prefactor $1/N_h$ removes the
overcounting of each physical species. The $n_{\mathrm{dim}}\to\infty$
limit recovers the four-component pairing energy $\sum_a|\Delta_a|^2/U$.

If $E_{\vk\ell}$ and $U_{v\ell}(\vk)$ are eigenvalues and normalized
eigenvectors of $\mathcal H(\vk)$, the densities follow directly from the
particle and hole weights,
\begin{align}
 n_\uparrow&=\frac{1}{N_h}\sum_{\vk,\ell}
 f(E_{\vk\ell})\sum_{x+y\,\mathrm{even}}|U_{v(x,y),\ell}(\vk)|^2,
 \nonumber\\
 n_\downarrow&=\frac{1}{N_h}\sum_{\vk,\ell}
 f(-E_{\vk\ell})\sum_{x+y\,\mathrm{odd}}|U_{v(x,y),\ell}(\vk)|^2.
 \label{eq:densities}
\end{align}

\section{Canonical formulation and phase boundaries}

At fixed $(\mu,h)$ the BdG calculation gives the grand potential and
spin densities.  For the canonical calculation we prescribe
$\nav=(n_\uparrow+n_\downarrow)/2$ and $m=(n_\uparrow-n_\downarrow)/2$.
For each trial $(\Delta,Q)$, we solve Eq.~\eqref{eq:lo1-densities} or
\eqref{eq:densities} for the chemical potentials that give
$n_\uparrow=\nav+m$ and $n_\downarrow=\nav-m$.  At each truncation we
then minimize the pairing-channel Helmholtz free energy
\begin{equation}
 F_{n_{\mathrm{dim}}}
 =\Omega_{n_{\mathrm{dim}}}+\mu_\uparrow n_\uparrow+\mu_\downarrow n_\downarrow
 =\Omega_{n_{\mathrm{dim}}}+2\mu\nav+2hm
 \label{eq:canonical-f}
\end{equation}
over the pairing parameters subject to these density constraints.

We fit the optimized $F_{n_{\mathrm{dim}}}$ of each LO branch linearly
in $1/n_{\mathrm{dim}}$ and compare the intercepts at
$1/n_{\mathrm{dim}}=0$.  For the phase diagram we use
$n_{\mathrm{dim}}=8,12,16$ for LO1 and $3,4,5$ for LO2.
Figure~2 of the main text illustrates the convergence at $n=2\nav=0.64$
for $P=m/\nav=0.375$ and $0.500$.  At each polarization we use a common
$160\times160$ momentum mesh, with $n_{\mathrm{dim}}=4,5,6,8,10,12,16,20$
for LO1 and $3,\ldots,8$ for LO2. At both polarizations the optimized
free energies of LO1 and LO2 vary almost linearly with $1/n_{\mathrm{dim}}$
($R^2>0.9997$ for all four fits). Both sets of cutoffs favor LO1 at
$P=0.375$ and LO2 at $P=0.500$.

\begin{figure}[htbp]
 \centering
 \includegraphics[width=.72\linewidth]{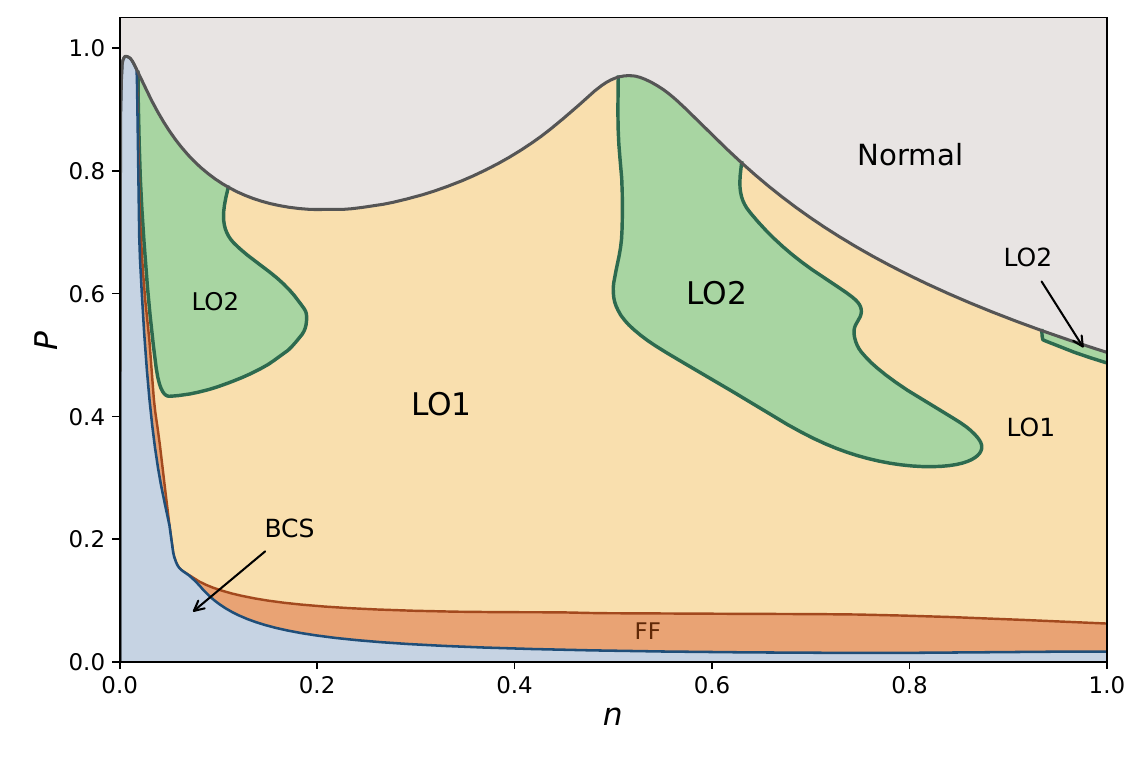}
 \caption{BdG states of lowest Helmholtz free energy at fixed $n$ and $P$
 before phase separation, for $U/t=4.5$ and $T/t=0.04$.  Where the energy
 splitting near the normal boundary falls below the numerical resolution,
 we extend the neighboring paired region to the onset line.}
 \label{fig:single-phase}
\end{figure}

Figure~\ref{fig:single-phase} shows the lowest-free-energy state at each
density and polarization before allowing macroscopic phase separation.
In addition to the broad central LO2 region, two LO2 pockets appear at
low density and near half filling.  We compare axial and diagonal FF
momenta.  The diagonal branch with $\vQ=(q,q)$ dominates the
low-polarization FF band between BCS and LO1.  Where the optimal momentum
vanishes continuously, we locate the BCS--FF boundary from the sign
change of the free-energy curvature at $\vQ=0$.  Crossings of the
optimized free energies determine the FF--LO1 and LO1--LO2 boundaries.
The linearized gap equation at the prescribed densities gives the
onset of pairing.

\section{Phase separation and independent LO1 solutions}
\label{sec:phase-separation-sm}

For each conserved density pair $\bm\rho=(\nav,m)$, let $F_s$ denote
the optimized pairing-channel free energy of branch $s$.  Including the
uniform Hartree energy gives
\begin{equation}
 F_{\rm hom}(\bm\rho)
 =\min_s F_s(\bm\rho)-U n_\uparrow n_\downarrow
 =\min_s F_s(\bm\rho)-U(\nav^2-m^2).
 \label{eq:hartree-hom}
\end{equation}
At fixed densities this common shift leaves the ordering of the branches
and their twist derivatives unchanged.  Its contribution to the energy of
a mixture depends on the density of each coexisting phase.

In the thermodynamic limit the interfacial energy per site vanishes.
Minimizing over the densities $\bm\rho_i$ and area fractions $w_i$ of
the coexisting phases gives the lower convex envelope
\begin{equation}
 F_{\rm hull}(\bm\rho)=
 \min_{\{w_i,\bm\rho_i\}}\sum_i w_i F_{\rm hom}(\bm\rho_i),
 \quad w_i\geq0,\quad \sum_i w_i=1,\quad
 \sum_i w_i\bm\rho_i=\bm\rho .
 \label{eq:canonical-hull}
\end{equation}
For two phases the weights obey the lever rule along the tie line.
We construct the lower convex hull in $(\nav,m,F_{\rm hom})$ and
convert to $(n,P)$ for plotting.  In these coordinates the constraints
read $n=\sum_i w_i n_i$ and $nP=\sum_i w_i n_i P_i$, since the conserved
spin imbalance is $2m=nP$.

Phase separation lowers the free energy wherever
$F_{\rm hom}-F_{\rm hull}>0$.  On fixed-$n$ cuts we bracket the boundary
between adjacent points on and above the hull, using a tolerance of
$10^{-8}t$ for contact.  The red contour in Fig.~3 of the main text
interpolates the crossings around the main connected region.  This region
cuts into the dilute LO2 pocket and preempts the resolved FF regions
in Fig.~\ref{fig:single-phase}, where all 118 FF points lie above the
lower convex envelope.  A separate narrow strip of LO1--LO2 coexistence
along the lower edge of the central LO2 region has a maximum free-energy
gain of $8.1\times10^{-5}t$ on our grid and is omitted from Fig.~3.

\subsection{LO1 spinor with independent amplitudes and momenta}

For a separate check at $U/t=5$ and $T/t=0.04$, we allow the
amplitudes $\Delta_\pm$ and momentum magnitudes $q_\pm$ to vary
independently.  Write the two physical pair momenta as
$\vQ_+=+q_+\hat{\bm x}$ and
$\vQ_-=-q_-\hat{\bm x}$, and define
\begin{equation}
 q=\frac{q_++q_-}{2},\qquad
 c=\frac{q_+-q_-}{2}.
\end{equation}
The spinor is
\begin{align}
 \Psi_{\vk,2i-1}
 &=c^\dagger_{(3-2i)q-k_x+c/2,-k_y,\downarrow},\nonumber\\
 \Psi_{\vk,2i}
 &=c_{(2i-2)q+k_x+c/2,k_y,\uparrow},
 \qquad i=1,\ldots,n_{\mathrm{dim}}.
 \label{eq:lo1-independent-spinor}
\end{align}
When $q_+=q_-=Q$ and $c=0$, this reduces to
Eq.~\eqref{eq:lo1-spinor}.  The diagonal BdG entries are
\begin{align}
 \mathcal H_{2i-1,2i-1}(\vk)
 &=-\xi_{(3-2i)q-k_x+c/2,-k_y,\downarrow},\nonumber\\
 \mathcal H_{2i,2i}(\vk)
 &=\xi_{(2i-2)q+k_x+c/2,k_y,\uparrow},
 \label{eq:lo1-independent-diag}
\end{align}
and the links alternate between the two real amplitudes,
\begin{equation}
 \mathcal H_{j+1,j}(\vk)=\mathcal H_{j,j+1}(\vk)
 =
 \begin{cases}
  \Delta_+,&j\text{ odd},\\
  \Delta_-,&j\text{ even}.
 \end{cases}
 \label{eq:lo1-independent-offdiag}
\end{equation}
Taking $q_+=q_-=Q$ and $\Delta_+=\Delta_-=\Delta$ recovers the
LO1 matrix of Eq.~\eqref{eq:lo1-bdg} used for the $U/t=4.5$ phase diagram.
At $U/t=5$, independent optimization lowers the free energy relative to
equal-amplitude LO1 at some points inside the phase-separation region.

\section{Ginzburg--Landau expansion of the checkerboard state}

\subsection{Hubbard--Stratonovich decoupling and the effective action}

To determine the relative phases of the LO2 components, we expand the
pairing action at fixed $(\mu,h)$. The imaginary-time action of the
attractive Hubbard model is
\begin{equation}
 S=\int_0^\beta d\tau\bigg[\sum_{\vk\sigma}\bar c_{\vk\sigma}
 (\partial_\tau+\xi_{\vk\sigma})c_{\vk\sigma}
 -U\sum_{\bm q}\bar B(\bm q,\tau)B(\bm q,\tau)\bigg],
 \label{eq:action}
\end{equation}
where $\beta=1/T$ and the pair operator is
\begin{equation}
 B(\bm q,\tau)=\sum_{\vk}c_{\bm q-\vk,\downarrow}(\tau)c_{\vk,\uparrow}(\tau).
 \label{eq:pairop}
\end{equation}
We decouple the interaction with a complex pairing field $b$ and use
$c_{\vk\sigma}(\tau)=\sqrt T\sum_n c_{K\sigma}\ee^{-i\omega_n\tau}$
and $b(\bm q,\tau)=\sum_\ell b(q)\ee^{-i\Omega_\ell\tau}$,
with $K=(\vk,i\omega_n)$ and $q=(\bm q,i\Omega_\ell)$. A prime on an
external sum denotes $\sum_q'\equiv\sum_\ell\sum_{\bm q}$, while a
fermion loop uses $\sum_K=T\sum_n\sum_{\vk}$. Integrating out the
fermions gives
\begin{equation}
 S_{\rm eff}=\frac{\beta}{U}\sum_q'|b(q)|^2-\Tr\ln M_0
 +\sum_{r\geq1}\frac{(-1)^r}{r}\Tr\bigl[(M_0^{-1}M_1)^r\bigr],
 \label{eq:seff}
\end{equation}
where the trace runs over momentum, frequency, and Nambu indices. The
normal-state inverse propagator and the pairing perturbation are
\begin{equation}
 M_0(K,K')=\delta_{K,K'}\begin{pmatrix}
 G_{0\uparrow}^{-1}(K)&0\\
 0&-G_{0\downarrow}^{-1}(-K)
 \end{pmatrix},
 \label{eq:m0}
\end{equation}
\begin{equation}
 M_1(K,K')=\begin{pmatrix}
 0 & \bar b(K-K')\\
 b(K'-K) & 0
 \end{pmatrix},
 \label{eq:m1}
\end{equation}
with $G_{0\sigma}(K)=(i\omega_n-\xi_{\vk\sigma})^{-1}$. For static
pairing, $\Delta_{\bm q}=b(\bm q,0)$ and the change in the grand
potential is $\delta\Omega_{\rm GL}=T[S_{\rm eff}(b)-S_{\rm eff}(0)]$.

\subsection{Quadratic term and selection of the four momenta}

The second-order trace is
\begin{equation}
 \delta S^{(2)}=\frac{1}{2}\Tr\bigl[(M_0^{-1}M_1)^2\bigr]
 =-\beta\sum_q'\bar b(q)\chi_0(q)b(q),
 \label{eq:s2}
\end{equation}
where $\chi_0(q)=\sum_K G_{0\uparrow}(K)G_{0\downarrow}(q-K)$
is the bare pair susceptibility. Including the decoupling term gives
\begin{equation}
 S^{(2)}=\beta\sum_q'\bar b(q)\left[\frac{1}{U}-\chi_0(q)\right]b(q).
 \label{eq:s2full}
\end{equation}
The maximum of $\chi_0(\bm q,0)$ selects the leading pairing momentum.
A maximum at $\bm q=0$ favors uniform BCS pairing, whereas a maximum
at finite momentum favors a modulated state. The normal-state instability occurs
when $\max_{\bm q}\chi_0(\bm q,0)=1/U$. For an incommensurate maximum
along a lattice axis, square symmetry gives four degenerate momenta
\begin{equation}
 \vQ_1=Q\hat{\bm{x}},\quad \vQ_2=Q\hat{\bm{y}},\quad
 \vQ_3=-Q\hat{\bm{x}},\quad \vQ_4=-Q\hat{\bm{y}}.
 \label{eq:starofq}
\end{equation}
The quadratic grand potential is then
\begin{equation}
 \delta\Omega_{\rm GL}^{(2)}=\alpha\sum_{i=1}^{4}|\Delta_{\vQ_i}|^2,
 \qquad \alpha=\alpha(\vQ_i),\qquad
 \alpha(\bm q)=\frac{1}{U}-\chi_0(\bm q,0).
 \label{eq:f2}
\end{equation}
The common coefficient $\alpha$ leaves FF, LO1, and LO2 degenerate at
fixed total pairing weight. Their energies split at quartic order.

\subsection{Quartic vertex}

The fourth-order term in Eq.~\eqref{eq:seff} is
\begin{align}
 S^{(4)}&=\frac{1}{4}\Tr\bigl[(M_0^{-1}M_1)^4\bigr]
 \nonumber\\
 &=\frac{\beta}{2}\sum_{q_1+q_3=q_2+q_4}'
 \bar b(q_1)\bar b(q_3)b(q_2)b(q_4)\,\Pi(q_i),
 \label{eq:s4}
\end{align}
where the one-loop vertex is
\begin{equation}
 \Pi(q_i)=\sum_K G_{0\uparrow}(K)G_{0\downarrow}(q_1-K)
 G_{0\uparrow}(K-q_1+q_2)G_{0\downarrow}(q_4-K).
 \label{eq:vertex}
\end{equation}
For the static momenta in Eq.~\eqref{eq:starofq}, momentum conservation
allows three classes of contractions. Below, $\vQ_i$ in a propagator
denotes $(\vQ_i,0)$.

\paragraph{(a) All four legs equal.}
For $q_1=q_2=q_3=q_4=\vQ_i$, the vertex is
\begin{equation}
 \Pi^{(a)}=\sum_K G_{0\uparrow}^2(K)G_{0\downarrow}^2(\vQ_i-K),
 \label{eq:pia}
\end{equation}
which generates the self-interaction of each component,
\begin{equation}
 \delta\Omega^{(a)}=\frac{\Pi^{(a)}}{2}\sum_{i=1}^{4}|\Delta_{\vQ_i}|^4.
 \label{eq:fa}
\end{equation}

\paragraph{(b) Collinear pair $q_1=\vQ_1$, $q_3=-\vQ_1$.}
The two remaining momenta may lie along either lattice axis,
\begin{align}
 \Pi^{(b1)}&=\sum_K G_{0\uparrow}^2(K)G_{0\downarrow}(\vQ_1-K)
 G_{0\downarrow}(-\vQ_1-K),\nonumber\\
 \Pi^{(b2)}&=\sum_K G_{0\uparrow}(K)G_{0\uparrow}(K-2\vQ_1)
 G_{0\downarrow}^2(\vQ_1-K),\nonumber\\
 \Pi^{(b3)}&=\sum_K G_{0\uparrow}(K)G_{0\downarrow}(\vQ_1-K)
 G_{0\uparrow}(K-\vQ_1+\vQ_2)G_{0\downarrow}(-\vQ_2-K).
 \label{eq:pib}
\end{align}
The remaining choice $q_2=-\vQ_2$, $q_4=\vQ_2$ gives
$\Pi^{(b4)}=\Pi^{(b3)}$ by reflection symmetry. The first two
contractions couple the densities at opposite momenta.
The last two convert an opposite-momentum pair of condensate
components along one axis into a pair along the other.
With $\Pi^{(b)}=\Pi^{(b1)}+\Pi^{(b2)}$, we obtain
\begin{align}
 \delta\Omega^{(b)}={}&\Pi^{(b)}
 \bigl(|\Delta_{\vQ_1}|^2|\Delta_{\vQ_3}|^2
 +|\Delta_{\vQ_2}|^2|\Delta_{\vQ_4}|^2\bigr)\nonumber\\
 &+2\Pi^{(b3)}\bigl(
 \bar\Delta_{\vQ_1}\bar\Delta_{\vQ_3}\Delta_{\vQ_2}\Delta_{\vQ_4}
 +\mathrm{H.c.}\bigr).
 \label{eq:fb}
\end{align}

\paragraph{(c) Orthogonal pair $q_1=\vQ_1$, $q_3=\vQ_2$.}
The two inequivalent contractions are
\begin{align}
 \Pi^{(c1)}&=\sum_K G_{0\uparrow}^2(K)G_{0\downarrow}(\vQ_1-K)
 G_{0\downarrow}(\vQ_2-K),\nonumber\\
 \Pi^{(c2)}&=\sum_K G_{0\uparrow}(K)G_{0\uparrow}(K-\vQ_1+\vQ_2)
 G_{0\downarrow}^2(\vQ_1-K).
 \label{eq:pic}
\end{align}
With $\Pi^{(c)}=\Pi^{(c1)}+\Pi^{(c2)}$, the coupling between
orthogonal modulations is
\begin{equation}
 \delta\Omega^{(c)}=\Pi^{(c)}
 \sum_{i=1,3}\sum_{j=2,4}|\Delta_{\vQ_i}|^2|\Delta_{\vQ_j}|^2.
 \label{eq:fc}
\end{equation}

\subsection{GL grand potential and phase locking}

\begin{figure}[!tb]
 \centering
 \includegraphics[width=.94\textwidth]{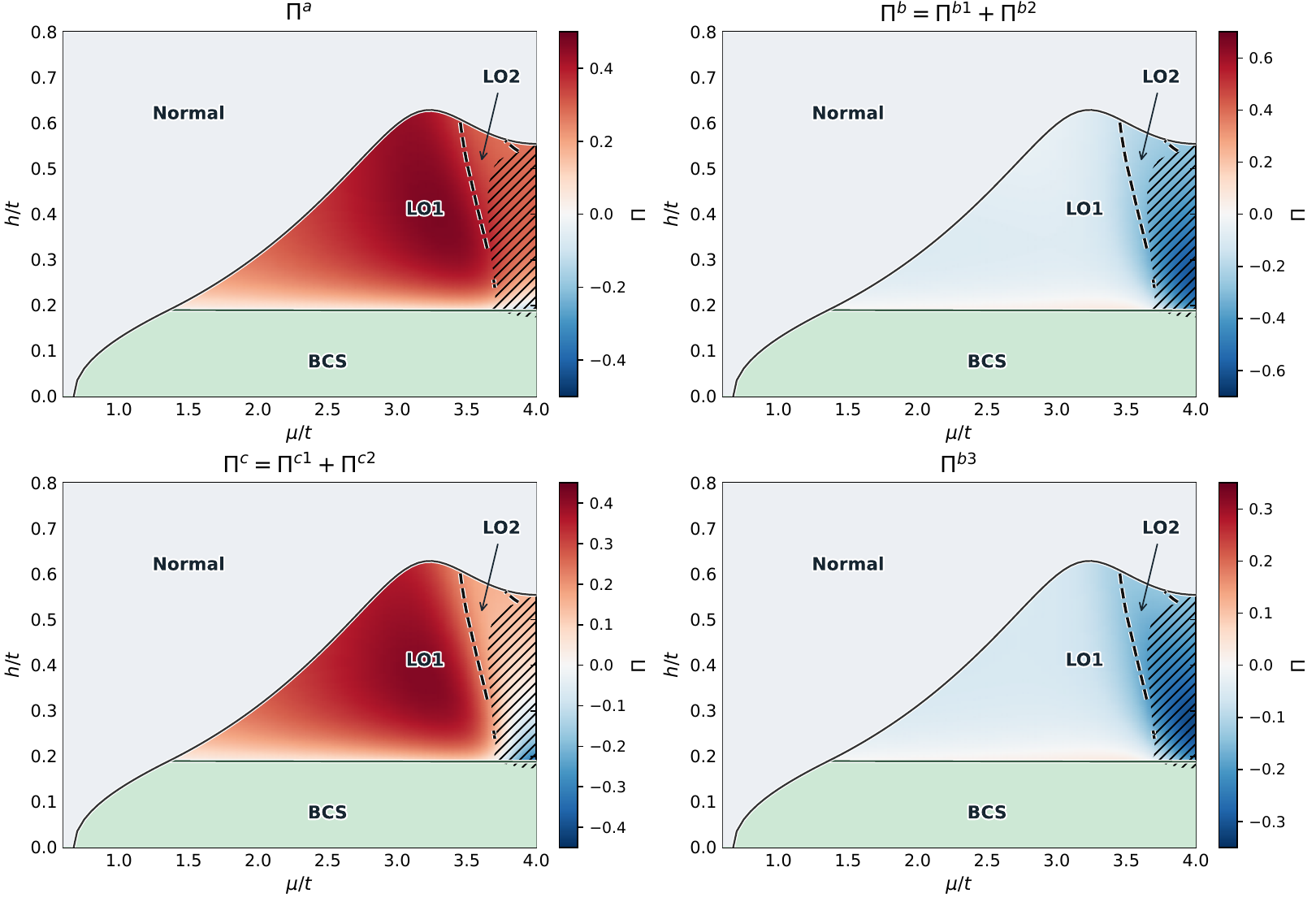}
 \caption{Bare GL quartic vertices $\Pi^{(a)}$, $\Pi^{(b)}$, $\Pi^{(c)}$,
 and $\Pi^{(b3)}$ at $U/t=3$ and $T/t=0.1$.
 Gray and green denote the normal and uniform BCS sectors, respectively.
 The upper solid curve marks the normal-state instability
 $\max_{\bm q}\chi_0(\bm q,0)=1/U$. The lower solid curve marks the
 change from zero to finite pairing momentum. Dashed curves separate
 LO1 and LO2 by comparison of their minimized GL grand potentials.
 Hatching marks regions where a negative quartic coefficient requires
 higher-order terms.}
 \label{fig:bareglmaps}
\end{figure}

Collecting Eqs.~\eqref{eq:f2}, \eqref{eq:fa}, \eqref{eq:fb},
and~\eqref{eq:fc} gives
\begin{align}
 \delta\Omega_{\rm GL}={}&\alpha\sum_{i=1}^{4}|\Delta_{\vQ_i}|^2
 +\frac{\Pi^{(a)}}{2}\sum_{i=1}^{4}|\Delta_{\vQ_i}|^4\nonumber\\
 &+\Pi^{(b)}\bigl(|\Delta_{\vQ_1}|^2|\Delta_{\vQ_3}|^2
 +|\Delta_{\vQ_2}|^2|\Delta_{\vQ_4}|^2\bigr)\nonumber\\
 &+\Pi^{(c)}\sum_{i=1,3}\sum_{j=2,4}
 |\Delta_{\vQ_i}|^2|\Delta_{\vQ_j}|^2\nonumber\\
 &+2\Pi^{(b3)}\bigl(
 \bar\Delta_{\vQ_1}\bar\Delta_{\vQ_3}\Delta_{\vQ_2}\Delta_{\vQ_4}
 +\mathrm{H.c.}\bigr).
 \label{eq:glfull}
\end{align}
For each pattern we take equal amplitudes on its occupied momenta
and minimize over the phases. Writing $I=\sum_i|\Delta_{\vQ_i}|^2$,
we obtain $\delta\Omega_{\rm GL}=\alpha I+b_s I^2$ with
\[
 b_{\rm FF}=\frac{\Pi^{(a)}}{2},\qquad
 b_{\rm LO1}=\frac{\Pi^{(a)}+\Pi^{(b)}}{4},\qquad
 b_{\rm LO2}=\frac{\Pi^{(a)}+\Pi^{(b)}+2\Pi^{(c)}-2|\Pi^{(b3)}|}{8}.
\]
For $\alpha<0$ and positive quartic coefficients, the smallest $b_s$
gives the lowest grand potential, $-\alpha^2/(4b_s)$ relative to the
normal state. Figure~\ref{fig:bareglmaps} illustrates this selection
at weaker coupling, $U/t=3$ and $T/t=0.1$.

Only the last term of Eq.~\eqref{eq:glfull} depends on the phases
$\theta_i=\arg\Delta_{\vQ_i}$. For the equal-amplitude checkerboard
state, $\Delta_{\vQ_i}=\Delta\ee^{i\theta_i}$, it becomes
\begin{equation}
 \delta\Omega_{\rm lock}=4\Pi^{(b3)}\Delta^4
 \cos(\theta_2+\theta_4-\theta_1-\theta_3).
 \label{eq:flock}
\end{equation}
Figure~\ref{fig:bareglmaps} shows $\Pi^{(b3)}<0$ over most of the LO
region, including the LO2 sector. For this sign the minimum occurs at
\begin{equation}
 \theta_1+\theta_3=\theta_2+\theta_4 \pmod{2\pi}.
 \label{eq:lockresult}
\end{equation}
This constraint gaps one combination of the four phases. The other
three can be parametrized by
\begin{equation}
 \bigl(\ee^{i\theta_1},\ee^{i\theta_2},\ee^{i\theta_3},\ee^{i\theta_4}\bigr)
 =\ee^{i\theta}\bigl(\ee^{i\phi_x},\ee^{i\phi_y},
 \ee^{-i\phi_x},\ee^{-i\phi_y}\bigr),
 \label{eq:phaseparam}
\end{equation}
where $\theta$ is the common superfluid phase and the translational
phasons $\phi_j=Qu_j$ describe displacements $u_j$ along $j=x,y$.
For incommensurate $Q$, both phasons can slide freely. A simultaneous
shift of $(\theta,\phi_x,\phi_y)$ by $(\pi,\pi,\pi)$ leaves all four
components unchanged. The order-parameter manifold is thus
$[U(1)_\theta\times U(1)_{\phi_x}\times U(1)_{\phi_y}]/\mathbb Z_2$.
This identification allows a half vortex bound to a half winding of
each phason.

\section{Pair fluctuation theory}

For either LO state, group the particle and hole components of the
spinor as $\Psi_{\kv}=(\psi_{\kv\uparrow},\tilde\psi_{-\kv\downarrow}^\dagger)^{\mathsf T}$.
The kinetic energy and the interaction in the folded pair channels are
\begin{align}
 H_0&=\sum_{\kv\sigma}\psi_{\kv\sigma}^\dagger
 \mathcal H_{0\sigma}(\kv)\psi_{\kv\sigma},\\
 H_{\rm int}&=-U\sum_{\kv,\kv',\q,\mu,\nu}
 b^\dagger_{\kv\q,\mu}\Gamma^{\mu\nu}b_{\kv'\q,\nu},
 \label{eq:H_pair}
\end{align}
where $\mu=(\mu_1,\mu_2)$ labels a pair of folded components,
\begin{equation}
 b^\dagger_{\kv\q,\mu}=
 \psi^{\dagger\mu_1}_{\kv+\q/2,\uparrow}
 \tilde\psi^{\dagger\mu_2}_{-\kv+\q/2,\downarrow},
 \qquad
 \Gamma^{\mu\nu}=R^\mu R^\nu\delta^{\mu\nu}.
\end{equation}
The entries $R^\mu$ of the real pairing matrix are one on the active
channels and zero elsewhere. The physical gap block is
$\Delta_R=\Delta R$, with $\Delta$ the amplitude of each Fourier
component. The normalized direction for projections is
$\tilde R=R/\sqrt{S_R}$, where $S_R=\Tr(RR^\dagger)$.
These definitions allow a nonsymmetric $R$.

The free Green's function is diagonal in the folded components,
$G^{ab}_{0\sigma}(K)=\delta^{ab}G^a_{0\sigma}(K)$.
Pairing mixes these components in the dressed propagator.
For $\mathcal P=(\bm q_g,i\Omega_\ell)$ the spin-symmetrized $G_0G$
susceptibility and the ladder on the active channels are
\begin{align}
 \chi^{\mu\nu}(\mathcal P)
 &=\frac{R^\mu R^\nu}{2}\sum_K\big[
 G^{\mu_1\nu_1}_{0\uparrow}(K)G^{\mu_2\nu_2}_{\downarrow}(\mathcal P-K)
 +G^{\mu_1\nu_1}_{\uparrow}(K)G^{\mu_2\nu_2}_{0\downarrow}(\mathcal P-K)\big],\\
 \boldsymbol t(\mathcal P)&=-[U^{-1}\mathbf 1-\boldsymbol\chi(\mathcal P)]^{-1}.
\end{align}
The displacement $\bm q_g$ shifts all ordering momenta by the same amount.
To evaluate the self-energy we retain the BdG pairing direction,
\begin{equation}
 \boldsymbol t(\mathcal P)\simeq
 \ket{\tilde R}\bra{\tilde R}\boldsymbol t(\mathcal P)
 \ket{\tilde R}\bra{\tilde R}.
\end{equation}
The spin-up self-energy is
\begin{equation}
 \Sigma^{ab}_{\uparrow}(K)=\sum_{\mathcal P,c,d}
 t^{ac,bd}(\mathcal P)G^{dc}_{0\downarrow}(\mathcal P-K) R^{ac}R^{bd}.
\end{equation}
In the pseudogap approximation we evaluate the bare line at
$\mathcal P=0$. Using $(R^{ac})^2=R^{ac}$ and the two factors of
$1/\sqrt{S_R}$ in the projection gives
\begin{align}
 \Sigma^{ab}_\uparrow(K)&\simeq
 -\Delta^2\sum_c R^{ac}G^c_{0\downarrow}(-K)(R^\dagger)^{cb}
 =-(\Delta_R G_{0\downarrow}(-K)\Delta_R^\dagger)^{ab},
 \label{eq:SE}\\
 \Sigma_\downarrow(K)&\simeq-\Delta_R^\dagger G_{0\uparrow}(-K)\Delta_R,\\
 -\Delta^2&=\frac{1}{S_R}\sum_{\mathcal P}\bra{\tilde R}
 \boldsymbol t(\mathcal P)\ket{\tilde R}
 =\frac{1}{S_R^2}\sum_{\mathcal P}\bra R\boldsymbol t(\mathcal P)\ket R .
\end{align}

For the stability test we project the inverse of the full ladder,
\begin{equation}
 -\bra{\tilde R}\boldsymbol t^{-1}(\mathcal P)\ket{\tilde R}
 =\frac1U-\chi(\mathcal P),\qquad
 \chi(\mathcal P)=\bra{\tilde R}\boldsymbol\chi(\mathcal P)\ket{\tilde R}.
\end{equation}
Writing this contraction as a trace yields
\begin{align}
 \chi(\mathcal P)=\frac12\sum_K\Tr\big[&
 G_{0\uparrow}(K)\tilde R G_\downarrow^{\mathsf T}(\mathcal P-K)\tilde R^\dagger
 +G_{\uparrow}(K)\tilde R G_{0\downarrow}^{\mathsf T}(\mathcal P-K)\tilde R^\dagger\big].
\end{align}
At the real BdG saddle the normal propagators are symmetric. We use the
spectral decomposition
\begin{equation}
 [i\omega_n-\mathcal H_{\rm BdG}(\kv)]^{-1}
 =\sum_m\frac{\ket m\bra m}{i\omega_n-E_m(\kv)}
 =\begin{pmatrix}
 G_\uparrow(K)& F(K)\\
 F^\dagger(K)&-G_\downarrow(-K)
 \end{pmatrix},
\end{equation}
where $F(K)$ denotes the anomalous propagator. Projecting the eigenvector
$\ket m$ onto the particle or hole sector gives $\ket{m_\sigma}$, so
for $\sigma=+1$ (up) and $-1$ (down),
\begin{equation}
 \sigma G_\sigma(\sigma K)=\sum_m
 \frac{\ket{m_\sigma}\bra{m_\sigma}}{i\omega_n-E_m(\kv)}.
\end{equation}
Let $\ket{\alpha_\sigma}$ and $\xi_{\alpha\sigma}$ denote the eigenstates
and energies of the free folded Hamiltonian. For the term with a bare
spin-up line we find
\begin{align}
 \chi_{\uparrow\downarrow}(\mathcal P)
 &=\sum_K\Tr\big[G_{0\uparrow}(K)\tilde R
 G_{\downarrow}(\mathcal P-K)\tilde R^\dagger\big]\nonumber\\
 &=\sum_{K,m,\alpha}
 \frac{|\bra{\alpha_\uparrow}\tilde R\ket{m_\downarrow}|^2}
 {[i\omega_n-\xi_{\alpha\uparrow}(\kv)]
 [i\Omega_\ell-i\omega_n+E_m(\kv-\bm q_g)]}\nonumber\\
 &=\sum_{\kv,m,\alpha}
 \frac{1-f[-E_m(\kv-\bm q_g)]-f[\xi_{\alpha\uparrow}(\kv)]}
 {\xi_{\alpha\uparrow}(\kv)-E_m(\kv-\bm q_g)-i\Omega_\ell}
 |\bra{\alpha_\uparrow}\tilde R\ket{m_\downarrow}|^2 .
\end{align}
The term with a bare spin-down line follows by interchanging the spins
and changing the summation variable $K\mapsto\mathcal P-K$,
\begin{equation}
 \chi_{\downarrow\uparrow}(\mathcal P)=\sum_{\kv,m,\alpha}
 \frac{1-f[E_m(\bm q_g-\kv)]-f[\xi_{\alpha\downarrow}(\kv)]}
 {\xi_{\alpha\downarrow}(\kv)+E_m(\bm q_g-\kv)-i\Omega_\ell}
 |\bra{\alpha_\downarrow}\tilde R^\dagger\ket{m_\uparrow}|^2 .
\end{equation}
Here $f$ is the Fermi function. The static response in Fig.~4 of the
main text is the average of the two expressions at $\Omega_\ell=0$.

\section{Low-energy theory from phase twists}

We extract bare stiffnesses from the change in the Helmholtz free energy
per unit area \(F\) at fixed \(n_\uparrow,n_\downarrow\). We use
\(U/t=4.5\), \(T/t=0.04\), and \(n_{\rm dim}=20\) for LO1 and \(3\) for LO2.
For LO2, spatial variations of the common phase \(\theta\) and the
two phasons \(\phi_x,\phi_y\) define the twists
\begin{equation}
 A_{ij}=\partial_i\phi_j=Q\partial_i u_j,
 \qquad i,j=x,y,
 \qquad
 A_{i0}=\partial_i\theta.
 \label{eq:phase-twists}
\end{equation}
The local momentum of the condensate at \(\sigma Q\hat{\bm e}_j\)
shifts by \(\delta q_{\sigma j,i}=A_{i0}+\sigma A_{ij}\), with
\(\sigma=\pm1\). The quadratic energy is
\begin{equation}
 F_{\rm eff}
 =\frac12\int d^2r\,\sum_{I,J}
 \mathcal K_{IJ}A_I(\bm r)A_J(\bm r),
 \label{eq:low-energy-theory}
\end{equation}
where \(I\) denotes either \(ij\) or \(i0\), and the stiffness coefficients
are
\begin{equation}
 \mathcal K_{IJ}=\left.\frac{d^2F}{dA_I\,dA_J}\right|_{A=0}.
 \label{eq:stiffness-definition}
\end{equation}

To evaluate these total derivatives, we use the Legendre transform
\begin{equation}
 F=\Omega+\mu_\uparrow n_\uparrow+\mu_\downarrow n_\downarrow.
 \label{eq:free-energy-legendre-response}
\end{equation}
The uniform Hartree correction \(-U n_\uparrow n_\downarrow\) is
constant at fixed densities and drops out of the twist derivatives.
When a phase twist \(A_I\) is applied, the parameters \(\Delta_i\) and
\(\mu_\sigma\) adjust so that
\begin{equation}
 \frac{\partial\Omega}{\partial\Delta_i}=0,
 \qquad
 \frac{\partial\Omega}{\partial\mu_\sigma}=-n_\sigma.
 \label{eq:relaxed}
\end{equation}
Let \(\lambda\) collect the independent real coordinates of the pairing
fields and the chemical potentials \(\mu_\sigma\), with the uniform
Goldstone phases fixed. Differentiating Eq.~\eqref{eq:relaxed} gives
\begin{equation}
 0=
 \frac{\partial^2\Omega}{\partial\lambda_a\partial A_I}
 +\sum_b
 \frac{\partial^2\Omega}
 {\partial\lambda_a\partial\lambda_b}
 \frac{d\lambda_b}{dA_I},
 \label{eq:derivative}
\end{equation}
so the induced change of the relaxed parameters is
\begin{equation}
 \frac{d\lambda_a}{dA_I}
 =-\sum_b(\Omega_{\lambda\lambda}^{-1})_{ab}
 \frac{\partial^2\Omega}
 {\partial\lambda_b\partial A_I},
 \label{eq:lambda-response}
\end{equation}
with
\((\Omega_{\lambda\lambda})_{ab}
 =\partial^2\Omega/\partial\lambda_a\partial\lambda_b\).

At the real LO2 saddle we write \(\delta\Delta_i=\eta_i+i\chi_i\).
Three imaginary directions correspond to uniform shifts of
\(\theta,\phi_x,\phi_y\). Once we remove these Goldstone modes, the
only remaining imaginary fluctuation is the gapped relative phase,
parametrized by \(\chi_g\),
\begin{equation}
 (\chi_1,\chi_2,\chi_3,\chi_4)=\frac{\chi_g}{2}(1,-1,1,-1).
 \label{eq:gapped-phase-mode}
\end{equation}
At fixed \(A\), the twist enters the real dispersion through momentum
shifts.  Complex conjugation of the BdG matrix therefore sends
\(\chi_g\) to \(-\chi_g\) at the same \(A\) and leaves its spectrum
unchanged.  Thus \(\Omega(A,\eta,\mu,\chi_g)=\Omega(A,\eta,\mu,-\chi_g)\).
On the real branch, this implies
\(\Omega_{\chi_g A_I}=\Omega_{\chi_g\eta_i}
=\Omega_{\chi_g\mu_\sigma}=0\).  The \(\chi_g\) component of
Eq.~\eqref{eq:derivative} is then
\begin{equation}
 \frac{\partial^2\Omega}
 {\partial\chi_g\partial\chi_g}
 \frac{d\chi_g}{dA_I}=0.
 \label{eq:gapped-phase-decoupling}
\end{equation}
The gapped mode has nonzero curvature
\(\partial^2\Omega/\partial\chi_g^2\), so
\begin{equation}
 \frac{d\chi_g}{dA_I}=0.
 \label{eq:gapped-mode-fixed}
\end{equation}
The relaxation Hessian therefore uses \(\lambda=(\eta_i,\mu_\sigma)\).

Substituting Eq.~\eqref{eq:lambda-response} into the second derivative of
Eq.~\eqref{eq:free-energy-legendre-response} gives the relaxed stiffness
\begin{equation}
 \frac{d^2F}{dA_I\,dA_J}
 =
 \frac{\partial^2\Omega}{\partial A_I\partial A_J}
 -\sum_{a,b}
 \frac{\partial^2\Omega}{\partial A_I\partial\lambda_a}
 (\Omega_{\lambda\lambda})^{-1}_{ab}
 \frac{\partial^2\Omega}
 {\partial\lambda_b\partial A_J}.
 \label{eq:schur}
\end{equation}
This is the Schur complement obtained after eliminating the amplitude and
chemical-potential responses at fixed density.  The derivation for LO1 is
identical, with two amplitudes and a single phason \(\phi\).
The common phase \(\theta\) and the phason \(\phi\) exhaust the two
imaginary directions in LO1.

The superfluid density and phason curvatures are identified as
\begin{equation}
 \rho_{ij}=\mathcal K_{i0,j0},
 \qquad
 \kappa^{(\phi)}_{ij,kl}
 =\mathcal K_{ij,kl},
 \label{eq:stiffness}
\end{equation}
where \(\mathcal K\) denotes the relaxed second derivative in
Eq.~\eqref{eq:schur}.  The physical displacement moduli follow from
\begin{equation}
 C_{11}=Q^2\kappa^{(\phi)}_{xx,xx},\qquad
 C_{12}=Q^2\kappa^{(\phi)}_{xx,yy},\qquad
 C_{\rm shear}+C_{\rm rot}
 =Q^2\kappa^{(\phi)}_{xy,xy},
 \label{eq:elastic-in-phi}
\end{equation}
and
\begin{equation}
 C_{\rm shear}-C_{\rm rot}
 =Q^2\kappa^{(\phi)}_{xy,yx}.
 \label{eq:rotation}
\end{equation}
Thus the full elastic tensor, including lattice orientation locking, follows
from the two phason sectors.

\section{From phase curvatures to defect energies}
\subsection{Defect energy in real space}
The LO2 modulation is a square solid locked by the underlying lattice.
The atomic square lattice has only discrete fourfold rotational symmetry,
so the orientation of the modulation is not a continuous Goldstone
coordinate. Both symmetric shear and rotation relative to the lattice
cost energy. In terms of the phason gradients $A_{ij}=Q\partial_i u_j$,
the harmonic elastic energy density is
\begin{align}
 F_u={}&\frac{C_{11}}{2Q^2}(A_{xx}^2+A_{yy}^2)
       +\frac{C_{12}}{Q^2}A_{xx}A_{yy}\nonumber\\
 &+\frac{C_{\rm shear}}{2Q^2}(A_{xy}+A_{yx})^2
  +\frac{C_{\rm rot}}{2Q^2}(A_{xy}-A_{yx})^2.
 \label{eq:elastic-in-a}
\end{align}
Here the unit-volume convention makes $F_u$ the uniform elastic
contribution to $F$.  For nonuniform fields, the corresponding energy
density is integrated over space.  A rigid infinitesimal rotation
$u_x=-\omega y$, $u_y=\omega x$ costs $2C_{\rm rot}\omega^2$ per unit
area.
Stability of the locked state requires $C_{11}>|C_{12}|$, $C_{\rm shear}>0$, and
$C_{\rm rot}>0$.

Collect the gradients in
\begin{equation}
 \bm a=(A_{xx},A_{xy},A_{yx},A_{yy})^{\mathsf T},\qquad
 \kappa_{ab}=\left.\frac{d^2F}{da_a\,da_b}\right|_{A=0}.
 \label{eq:gradient-order}
\end{equation}
These are the relaxed derivatives of Eq.~\eqref{eq:schur}.

The energy density of the phasons $\phi_x,\phi_y$ is
$\mathcal H_\phi=\bm a^{\mathsf T}\boldsymbol{\kappa}_\phi\bm a/2$, where
\begin{equation}
 \boldsymbol{\kappa}_\phi=\frac1{Q^2}
 \begin{pmatrix}
 C_{11}&0&0&C_{12}\\
 0&B&D&0\\
 0&D&B&0\\
 C_{12}&0&0&C_{11}
 \end{pmatrix},\qquad
 B=C_{\rm shear}+C_{\rm rot},\quad
 D=C_{\rm shear}-C_{\rm rot}.
 \label{eq:full-elastic-kernel}
\end{equation}
Inversion exchanges opposite momenta, sending $\phi_j(\bm r)$ to
$-\phi_j(-\bm r)$ and $\theta(\bm r)$ to $\theta(-\bm r)$. This forbids
a bilinear coupling between their gradients. Fourfold symmetry makes the
common phase stiffness isotropic, $\rho_{ij}=\rho_s\delta_{ij}$.

For winding $\bm n=(n_x,n_y)$, the Burgers vector is
\begin{equation}
 \bm b=\frac{2\pi}{Q}\bm n,\qquad
 \oint d\phi_j=2\pi n_j.
 \label{eq:burgers-winding}
\end{equation}
The winding fixes the curl of the phase gradient, but the surrounding
smooth displacement must relax to minimize the complete elastic energy.
The logarithmic energy comes from scale-invariant gradients on the
annulus $a<r<L_{\rm sys}$. Thus $r\partial_r\phi_j$ and
$\partial_\varphi\phi_j$ depend only on the polar angle $\varphi$.
Since $\partial_\varphi(r\partial_r\phi_j)=r\partial_r(\partial_\varphi\phi_j)=0$
outside the core, $r\partial_r\phi_j$ is a constant $\beta_j$.
Integrating the two derivatives gives
\begin{equation}
 \phi_j(r,\varphi)=n_j\varphi+\beta_j\ln(r/a)+g_j(\varphi),
 \qquad g_j(\varphi+2\pi)=g_j(\varphi).
 \label{eq:real-space-profile}
\end{equation}
The term $\beta_j\ln(r/a)$ accounts for radial relaxation, and the
smooth periodic function $g_j$ allows angular relaxation at fixed winding.

Define $c=\cos\varphi$, $s=\sin\varphi$, and
$w_j=n_j+g_j'(\varphi)$, so that
$\int_0^{2\pi}w_j\,d\varphi=2\pi n_j$.  Then
\begin{equation}
 \bm a(r,\varphi)=\frac{\bm G(\varphi)}{r},\qquad
 \bm G=
 \begin{pmatrix}
 \beta_xc-w_xs\\
 \beta_yc-w_ys\\
 \beta_xs+w_xc\\
 \beta_ys+w_yc
 \end{pmatrix}.
 \label{eq:real-space-gradient}
\end{equation}
The radial integral $\int_a^{L_{\rm sys}}dr/r$ gives
\begin{equation}
 E_{\rm el}=E_{\rm core}+A_{\rm el}\ln(L_{\rm sys}/a),\qquad
 A_{\rm el}(\bm n)=\min_{\bm\beta,\{g_j\}}\frac12
 \int_0^{2\pi}d\varphi\,
 \bm G^{\mathsf T}\boldsymbol{\kappa}_\phi\bm G .
 \label{eq:real-space-minimum}
\end{equation}

\subsection{Minimization in momentum space}
To minimize this coefficient, it is useful to Fourier transform the
physical phase gradients, whose curl keeps track of the defect winding.
We use the continuum transform and its inverse,
\begin{equation}
 \begin{aligned}
 \widetilde f(\bm k)&=\int d^2r\,
 e^{-i\bm k\cdot\bm r}f(\bm r),\\
 f(\bm r)&=\int\frac{d^2k}{(2\pi)^2}\,
 e^{i\bm k\cdot\bm r}\widetilde f(\bm k).
 \end{aligned}
 \label{eq:elastic-fourier-convention}
\end{equation}
Thus spatial differentiation gives
$\widetilde{\partial_i f}=ik_i\widetilde f$, with singular fields
understood in the distributional sense. Here $\bm k$ is conjugate to
the physical coordinate $\bm r$. We write
$\bm k=k(c,s)$, where $k=|\bm k|$, $c=\cos\alpha$, and $s=\sin\alpha$.
The wavevector angle $\alpha$ differs from the real-space polar angle
$\varphi$ in Eq.~\eqref{eq:real-space-profile}.

For each phason $\phi_j$, introduce the two-component physical gradient
$\bm A_j=(A_{xj},A_{yj})^{\mathsf T}$, with $j=x,y$.
For a defect at the origin, Stokes' theorem applied to
Eq.~\eqref{eq:burgers-winding} gives
\begin{equation}
 \partial_xA_{yj}-\partial_yA_{xj}
 =2\pi n_j\delta^{(2)}(\bm r).
 \label{eq:real-space-defect-curl}
\end{equation}
The curl vanishes outside the core, while its integral over a region
containing the core is $2\pi n_j$. Since the full defect phase is
multivalued, applying $\widetilde A_{ij}=ik_i\widetilde\phi_j$
without accounting for its singularity would incorrectly eliminate this
curl. We instead transform Eq.~\eqref{eq:real-space-defect-curl}
directly. Using $\widetilde{\delta^{(2)}}=1$ gives
\begin{equation}
 i(k_x\widetilde A_{yj}-k_y\widetilde A_{xj})=2\pi n_j.
 \label{eq:fourier-curl}
\end{equation}

For each nonzero wavevector, choose the orthonormal directions
\begin{equation}
 \bm e_\parallel=(c,s)^{\mathsf T},\qquad
 \bm e_\perp=(-s,c)^{\mathsf T},
 \label{eq:fourier-unit-vectors}
\end{equation}
and decompose
$\widetilde{\bm A}_j=A_{\parallel,j}\bm e_\parallel+
A_{\perp,j}\bm e_\perp$.
Equation~\eqref{eq:fourier-curl} then fixes
\begin{equation}
 ik A_{\perp,j}=2\pi n_j,\qquad
 A_{\perp,j}=-\frac{2\pi i n_j}{k}.
 \label{eq:fourier-transverse-amplitude}
\end{equation}
The longitudinal amplitude remains free. For example, for
$\bm k=(k,0)$, the constraint fixes
$\widetilde A_{yj}=-2\pi i n_j/k$ while
$\widetilde A_{xj}$ can relax. The constraint applies to a single Fourier mode. The gradient at a
real-space point is the sum over all modes.

To identify the free component, write
$\phi_j=n_j\varphi+\chi_j$, where $\chi_j$ is single-valued and has
zero winding. Its gradient is curl-free and contributes
$i\bm k\widetilde\chi_j$ in Fourier space. Hence the general gradient
with the prescribed winding is
\begin{equation}
 \widetilde{\bm A}_j
 =-\frac{2\pi i n_j}{k}\bm e_\perp
  +ik\widetilde\chi_j\bm e_\parallel
 =-\frac{2\pi i}{k}
  (n_j\bm e_\perp-z_j\bm e_\parallel),
 \label{eq:fourier-gradient-parts}
\end{equation}
where
\begin{equation}
 z_j(k,\alpha)=\frac{k^2\widetilde\chi_j(\bm k)}{2\pi}.
 \label{eq:fourier-smooth-amplitude}
\end{equation}
The relative minus sign in the last expression follows from extracting
the common factor $-2\pi i/k$.

Collecting the gradients of the two phasons $\phi_x,\phi_y$ in the ordering
$(A_{xx},A_{xy},A_{yx},A_{yy})$ gives
\begin{equation}
 \widetilde{\bm a}(\bm k)
 =-\frac{2\pi i}{k}(\bm v_{\bm n}-P_\alpha\bm z),\qquad
 \bm v_{\bm n}=
 \begin{pmatrix}-sn_x\\-sn_y\\cn_x\\cn_y\end{pmatrix},\qquad
 P_\alpha=
 \begin{pmatrix}c&0\\0&c\\s&0\\0&s\end{pmatrix}.
 \label{eq:fourier-decomposition}
\end{equation}
Here $\bm z=(z_x,z_y)^{\mathsf T}$ contains the two smooth amplitudes.
The four rows of $P_\alpha$ correspond to the four gradient components,
and its columns correspond to $\chi_x$ and $\chi_y$. In particular,
$P_\alpha\bm z=(cz_x,cz_y,sz_x,sz_y)^{\mathsf T}$ describes a
longitudinal gradient for each phason $\phi_j$. The winding fixes the
transverse component $\bm v_{\bm n}$, which is orthogonal to the
longitudinal gradient of each phason, so
$P_\alpha^{\mathsf T}\bm v_{\bm n}=0$. The elastic tensor
$\boldsymbol{\kappa}_\phi$ can still couple the two components in the energy.

Parseval's identity gives the elastic energy in momentum space,
\begin{equation}
 E_{\rm el}-E_{\rm core}
 =\frac12\int\frac{d^2k}{(2\pi)^2}\,
 \widetilde{\bm a}^{\dagger}(\bm k)
 \boldsymbol{\kappa}_\phi\widetilde{\bm a}(\bm k).
 \label{eq:elastic-parseval}
\end{equation}
Substituting Eq.~\eqref{eq:fourier-decomposition} into the elastic energy
and using $d^2k=k\,dk\,d\alpha$, we obtain the radial measure
\begin{equation*}
 \frac{k\,dk}{(2\pi)^2}\frac{4\pi^2}{k^2}
 =\frac{dk}{k}.
\end{equation*}
Thus the factors of $2\pi$ cancel, leaving
\begin{equation}
 E_{\rm el}-E_{\rm core}
 =\frac12\int_{1/L_{\rm sys}}^{1/a}\frac{dk}{k}
 \int_0^{2\pi}d\alpha\,
 (\bm v-P_\alpha\bm z)^{\dagger}
 \boldsymbol{\kappa}_\phi(\bm v-P_\alpha\bm z),
 \label{eq:fourier-energy}
\end{equation}
where $\bm v\equiv\bm v_{\bm n}$. The infrared and ultraviolet cutoffs
represent the system size and core radius, respectively.

At a fixed direction, define the projected elastic kernel and linear
coupling
\begin{equation}
 \mathsf M_\alpha=P_\alpha^{\mathsf T}\boldsymbol{\kappa}_\phi P_\alpha,
 \qquad
 \bm h_\alpha=P_\alpha^{\mathsf T}\boldsymbol{\kappa}_\phi\bm v.
 \label{eq:fourier-projected-minimization}
\end{equation}
Stability makes $\mathsf M_\alpha$ positive definite. Writing a general
amplitude as $\bm z=\bm z_R+i\bm z_I$, with real vectors
$\bm z_R,\bm z_I$, gives
\begin{equation}
 \begin{aligned}
 &(\bm v-P_\alpha\bm z)^{\dagger}
 \boldsymbol{\kappa}_\phi(\bm v-P_\alpha\bm z)\\
 &\quad=(\bm v-P_\alpha\bm z_R)^{\mathsf T}
 \boldsymbol{\kappa}_\phi(\bm v-P_\alpha\bm z_R)
 +\bm z_I^{\mathsf T}\mathsf M_\alpha\bm z_I.
 \end{aligned}
 \label{eq:fourier-real-minimizer}
\end{equation}
The imaginary part therefore vanishes at the minimum, and the remaining
quadratic form can be written with ordinary transposes,
\begin{equation}
 \mathcal W(\bm z)
 =\bm v^{\mathsf T}\boldsymbol{\kappa}_\phi\bm v
 -2\bm z^{\mathsf T}\bm h_\alpha
 +\bm z^{\mathsf T}\mathsf M_\alpha\bm z.
 \label{eq:fourier-quadratic-form}
\end{equation}
Differentiation gives
$\mathsf M_\alpha\bm z=\bm h_\alpha$, or equivalently
$P_\alpha^{\mathsf T}\boldsymbol{\kappa}_\phi
(\bm v-P_\alpha\bm z)=0$. Consequently,
\begin{align}
 \bm z_*&=\mathsf M_\alpha^{-1}\bm h_\alpha
 =(P_\alpha^{\mathsf T}\boldsymbol{\kappa}_\phi P_\alpha)^{-1}
 P_\alpha^{\mathsf T}\boldsymbol{\kappa}_\phi\bm v,\nonumber\\
 \mathcal W_{\bm n}(\alpha)
 &=\bm v^{\mathsf T}\boldsymbol{\kappa}_\phi\bm v
 -\bm h_\alpha^{\mathsf T}\mathsf M_\alpha^{-1}\bm h_\alpha,\nonumber\\
 A_{\rm el}(\bm n)&=\frac12\int_0^{2\pi}
 \mathcal W_{\bm n}(\alpha)\,d\alpha.
 \label{eq:fourier-minimum}
\end{align}
The subtracted term is nonnegative and is the energy gained through
smooth displacement relaxation. Since $P_\alpha$, $\bm v$, and the
local kernel contain no dependence on $k$, the minimizing $\bm z_*$
depends on $\alpha$ alone. The $k$ integral in Eq.~\eqref{eq:fourier-energy}
then gives $\ln(L_{\rm sys}/a)$ as in Eq.~\eqref{eq:real-space-minimum}.
The minimizer is $\pi$-periodic because both $P_\alpha$
and $\bm v$ change sign under $\alpha\to\alpha+\pi$, while
$\mathsf M_\alpha$ and $\bm h_\alpha$ remain unchanged. This ensures
$\widetilde{\bm a}(-\bm k)=\widetilde{\bm a}(\bm k)^*$, as required
for a real displacement gradient.

The amplitudes $z_j$ describe the same radial and angular relaxation
as $\chi_j=\beta_j\ln(r/a)+g_j(\varphi)$ in real space.
For example, the distributional identity
$\nabla^2\ln(r/a)=2\pi\delta^{(2)}(\bm r)$ implies
\begin{equation}
 \widetilde{\ln(r/a)}=-\frac{2\pi}{k^2},\qquad k\ne0.
 \label{eq:fourier-radial-logarithm}
\end{equation}
Thus $\beta_j\ln(r/a)$ contributes the angle-independent amplitude
$z_j=-\beta_j$. Nonconstant angular harmonics of $g_j$ supply the
angular dependence of $z_j$.

\subsection{Analytic dislocation coefficient and fractional defects}

For the kernel in Eq.~\eqref{eq:full-elastic-kernel},
\begin{equation}
 P_\alpha^{\mathsf T}\boldsymbol{\kappa}_\phi P_\alpha
 =\frac1{Q^2}
 \begin{pmatrix}
 C_{11}c^2+Bs^2&(C_{12}+D)cs\\
 (C_{12}+D)cs&Bc^2+C_{11}s^2
 \end{pmatrix}.
 \label{eq:projected-elastic-kernel}
\end{equation}
For $\bm n=(1,0)$ its inverse gives
\begin{equation}
 \mathcal W_{(1,0)}(\alpha)
 =\frac{C_{11}(B^2-D^2)c^2+B(C_{11}^2-C_{12}^2)s^2}
 {Q^2\{C_{11}B+[(C_{11}-B)^2-(C_{12}+D)^2]c^2s^2\}}.
 \label{eq:angular-dislocation-kernel}
\end{equation}
The denominator is invariant under $c\leftrightarrow s$, so the
integrals weighted by $c^2$ and $s^2$ are equal.  Using
\begin{equation}
 \int_0^{2\pi}\frac{d\alpha}{p+q\,c^2s^2}
 =\frac{2\pi}{\sqrt{p(p+q/4)}},
 \qquad p>0,\quad p+q/4>0,
 \label{eq:angular-integral}
\end{equation}
we obtain the closed form
\begin{equation}
 \boxed{
 A_{\rm dis}=\frac{\pi}{Q^2}
 \frac{B(C_{11}^2-C_{12}^2)+C_{11}(B^2-D^2)}
 {\sqrt{C_{11}B[(C_{11}+B)^2-(C_{12}+D)^2]}}
 }.
 \label{eq:analytic-dislocation}
\end{equation}
It agrees with direct angular evaluation of
Eq.~\eqref{eq:fourier-minimum} and includes orientation locking.

For comparison, setting $C_{\rm rot}=0$ recovers a freely rotatable
square solid.  In that limit $C_{\rm shear}=C_{66}$ and the
conventional square-solid result can be written
\begin{align}
 \mu_{\rm el}&=C_{\rm shear},\quad \lambda=C_{12},\quad
 \gamma=C_{11}-C_{12}-2C_{\rm shear},\nonumber\\
 Y&=\frac{C_{11}^2-C_{12}^2}{C_{11}},\quad
 \zeta=\frac{Y\gamma}{\mu_{\rm el}(2\mu_{\rm el}+\gamma)},\quad
 Y_{\rm eff}=\frac{Y}{\sqrt{1+\zeta/4}},\nonumber\\
 A_{\rm dis}&=\frac{Y_{\rm eff}}{8\pi}
 \left(\frac{2\pi}{Q}\right)^2.
 \label{eq:young}
\end{align}

The minimized harmonic energy is quadratic in $\bm n$.
Fourfold rotation and reflection require equal diagonal coefficients
and forbid a mixed $n_xn_y$ term, giving
\begin{equation}
 A_{\rm el}(n_x,n_y)=A_{\rm dis}(n_x^2+n_y^2),\qquad
 A_{\rm el}(s_x/2,s_y/2)=\frac{A_{\rm dis}}2,
 \qquad s_x,s_y=\pm1.
 \label{eq:half-dislocation-energy}
\end{equation}
For a defect with $n_\theta=(2\pi)^{-1}\oint d\theta$, the four
condensate phases in Eq.~\eqref{eq:phaseparam} must have integer windings,
\begin{equation}
 N_{1,3}=n_\theta\pm n_x\in\mathbb Z,\qquad
 N_{2,4}=n_\theta\pm n_y\in\mathbb Z.
 \label{eq:lo2-component-windings}
\end{equation}
The smallest full dislocation has $|\bm b|=2\pi/Q$ and winds the induced
$2Q$-CDW phase by $4\pi$, making it a double CDW dislocation.
The allowed half-vortex composite
$(1/2,s_x/2,s_y/2)$ binds a single $2Q$-CDW dislocation in each direction.
Its elastic coefficient is exactly $A_{\rm dis}/2$ at harmonic order,
even when $C_{\rm rot}$ is nonzero.
Including the superfluid contribution, the logarithmic energies are
\begin{align}
 E_v&=\pi\rho_s\ln(L_{\rm sys}/a),\nonumber\\
 E_{\rm dis}&=A_{\rm dis}\ln(L_{\rm sys}/a),\nonumber\\
 E_{1/2}&=\left(\frac{\pi\rho_s}{4}
       +\frac{A_{\rm dis}}2\right)\ln(L_{\rm sys}/a).
 \label{eq:defect-energies}
\end{align}
Core energies, omitted here, add nonlogarithmic terms.
The conversion $\phi_j=Qu_j$ fixes both the $Q^2$ in the physical moduli
and the Burgers-vector normalization, so changing convention consistently
does not change these energies.

Balancing the logarithmic energy with the positional entropy
$2\ln(L_{\rm sys}/a)$ gives the bare defect scales
\begin{equation}
 T_v=\frac{\pi\rho_s}{2},\qquad
 T_{\rm dis}=\frac{A_{\rm dis}}2,\qquad
 T_{1/2}=\frac{\pi\rho_s}{8}+\frac{A_{\rm dis}}4.
 \label{eq:locked-defect-scales}
\end{equation}
Equating the bare dislocation and composite scales gives the
boundary between the two melting routes,
\begin{equation}
 T_{\rm dis}=T_{1/2}
 \quad\Longleftrightarrow\quad A_{\rm dis}=\frac{\pi\rho_s}{2}.
 \label{eq:locked-route-boundary}
\end{equation}
For $r=A_{\rm dis}/(\pi\rho_s)=T_{\rm dis}/T_v$ the lowest scale belongs
to a full dislocation for $r<1/2$, the fractional composite for
$1/2<r<3/2$, and a full vortex for $r>3/2$.
We use the relaxed BdG stiffnesses at the common reference temperature
$T/t=0.04$ to rank these scales. Both LO2 pockets favor dislocation-first melting
toward a charge-$4e$ state, as indicated by the purple hatching in
Fig.~3 of the main text. In the broad central LO2 region the composite
has the lowest scale.

\subsection{Weak-coupling estimate of the LO2 stiffnesses}

For the equal-amplitude LO2 state with the phase locking of
Eq.~\eqref{eq:lockresult}, the gradient energy at order
\(\Delta^2\) follows from the quadratic GL kernel
\(\alpha(\bm q)=1/U-\chi_0(\bm q,0)\) in Eq.~\eqref{eq:f2}.
Here \(\chi_0\) is the normal-state susceptibility built from two
bare Green's functions \(G_{0\sigma}\).
At a finite-momentum minimum \(Q\hat{\bm x}\), the first derivatives vanish and
reflection symmetry sets the mixed derivative to zero.  Thus
\[
 \alpha(Q\hat{\bm x}+\delta\bm q)-\alpha(Q\hat{\bm x})
 =\frac12\bigl(K_\parallel\delta q_x^2+K_\perp\delta q_y^2\bigr)
 +O(|\delta\bm q|^3),
\]
where \(K_\parallel=\partial_{q_x}^2\alpha\) and
\(K_\perp=\partial_{q_y}^2\alpha\) are evaluated at \(Q\hat{\bm x}\).
Inversion gives the same curvatures at \(-Q\hat{\bm x}\), and a
quarter turn interchanges them at \(\pm Q\hat{\bm y}\).

For \(j=x,y\) and \(\sigma=\pm1\), the component
\(\Delta\exp[i(\sigma Qr_j+\theta+\sigma\phi_j)]\) has local momentum
shift \(\delta\bm q_{\sigma j}=\bm\nabla\theta+\sigma\bm\nabla\phi_j\).
The two components along \(x\) therefore contribute
\[
 \delta\mathcal H_x=\frac{\Delta^2}{2}\sum_{\sigma=\pm1}
 \left[K_\parallel(\partial_x\theta+\sigma\partial_x\phi_x)^2
      +K_\perp(\partial_y\theta+\sigma\partial_y\phi_x)^2\right].
\]
The mixed terms cancel in the sum over \(\sigma\).  Adding the \(y\)
pair and using the twists in Eq.~\eqref{eq:phase-twists} gives
\[
 \delta\mathcal H_{\rm grad}=\Delta^2\left[
 (K_\parallel+K_\perp)(\bm\nabla\theta)^2
 +K_\parallel(A_{xx}^2+A_{yy}^2)
 +K_\perp(A_{xy}^2+A_{yx}^2)\right].
\]
A common phase gradient \(\partial_y\theta\) shifts the momenta
\(\pm Q\hat{\bm x}\) tangentially and \(\pm Q\hat{\bm y}\) radially.
A transverse phason gradient \(A_{yx}=\partial_y\phi_x\) shifts only
\(\pm Q\hat{\bm x}\), in opposite directions along \(y\).
Since \(A_{ij}=Q\partial_i u_j\), comparison with
Eqs.~\eqref{eq:elastic-in-a} and \eqref{eq:full-elastic-kernel} yields
\begin{equation}
 \rho_s=2\Delta^2(K_\parallel+K_\perp),\qquad
 \frac{C_{11}}{Q^2}=2\Delta^2 K_\parallel,\qquad
 \frac{B}{Q^2}=2\Delta^2 K_\perp,\qquad C_{12}=D=0 .
 \label{eq:dilute-gl-elastic}
\end{equation}
The absence of cross terms between \(\phi_x\) and \(\phi_y\) at this
order implies \(C_{\rm shear}=C_{\rm rot}=Q^2\Delta^2K_\perp\).

At each minimum, \(\bm\nabla_{\bm q}\alpha=0\) eliminates the term
linear in \(\Delta\) from \(\Omega_{A_I\eta_i}\).  The mixed derivatives
therefore scale as \(\Omega_{A_I\eta_i}=O(\Delta^3)\) and
\(\Omega_{A_I\mu_\sigma}=O(\Delta^2)\).  The amplitude curvatures scale
as \(\Delta^2\), the couplings \(\Omega_{\eta_i\mu_\sigma}\) as \(\Delta\),
and the normal-state density response remains finite.  In a regular GL
expansion, the relaxation term in Eq.~\eqref{eq:schur} thus enters at
order \(\Delta^4\).

Inserting Eq.~\eqref{eq:dilute-gl-elastic} into Eq.~\eqref{eq:analytic-dislocation}
gives
\[
 A_{\rm dis}=\frac{\pi}{Q^2}\sqrt{C_{11}B}
 =2\pi\Delta^2\sqrt{K_\parallel K_\perp},\qquad
 \frac{A_{\rm dis}}{\pi\rho_s}
 =\frac{\sqrt{K_\parallel K_\perp}}{K_\parallel+K_\perp}\leq\frac12 .
\]
The geometric mean reflects how a dislocation adapts to anisotropy.
For a winding of \(\phi_x\), the area-preserving stretch
\(x'=(K_\perp/K_\parallel)^{1/4}x\),
\(y'=(K_\parallel/K_\perp)^{1/4}y\) leaves the winding unchanged and
gives both squared gradients the same coefficient
\(\Delta^2\sqrt{K_\parallel K_\perp}\). A twist of the
common phase \(\theta\) has a radial component for at least one pair,
retaining the large contribution from \(K_\parallel\).

At low density the nearly isotropic dispersion makes \(\alpha\) weakly
dependent on the polar angle \(\varphi\) at fixed \(|\bm q|=Q\).
Since the radial derivative vanishes at the minimum,
\(K_\perp=Q^{-2}\partial_\varphi^2\alpha|_{(Q,0)}\) in polar coordinates.
In the isotropic limit the minima form a ring. A tangential shift
\(\delta q_y\) increases the radius by \(\delta q_y^2/(2Q)\) to leading
order, so the kernel increases only as
\(K_\parallel\delta q_y^4/(8Q^2)\). The lattice lifts this degeneracy.
For \(0<K_\perp\ll K_\parallel\), \(A_{\rm dis}/(\pi\rho_s)\) scales
as \(\sqrt{K_\perp/K_\parallel}\). In this limit,
\(A_{\rm dis}/(\pi\rho_s)<1/2\), placing the dilute LO2 state on the
dislocation-first side of the boundary in Eq.~\eqref{eq:locked-route-boundary}.
This favors an intermediate charge-\(4e\) phase.

\begin{figure}[htbp]
 \centering
 \includegraphics[width=\linewidth]{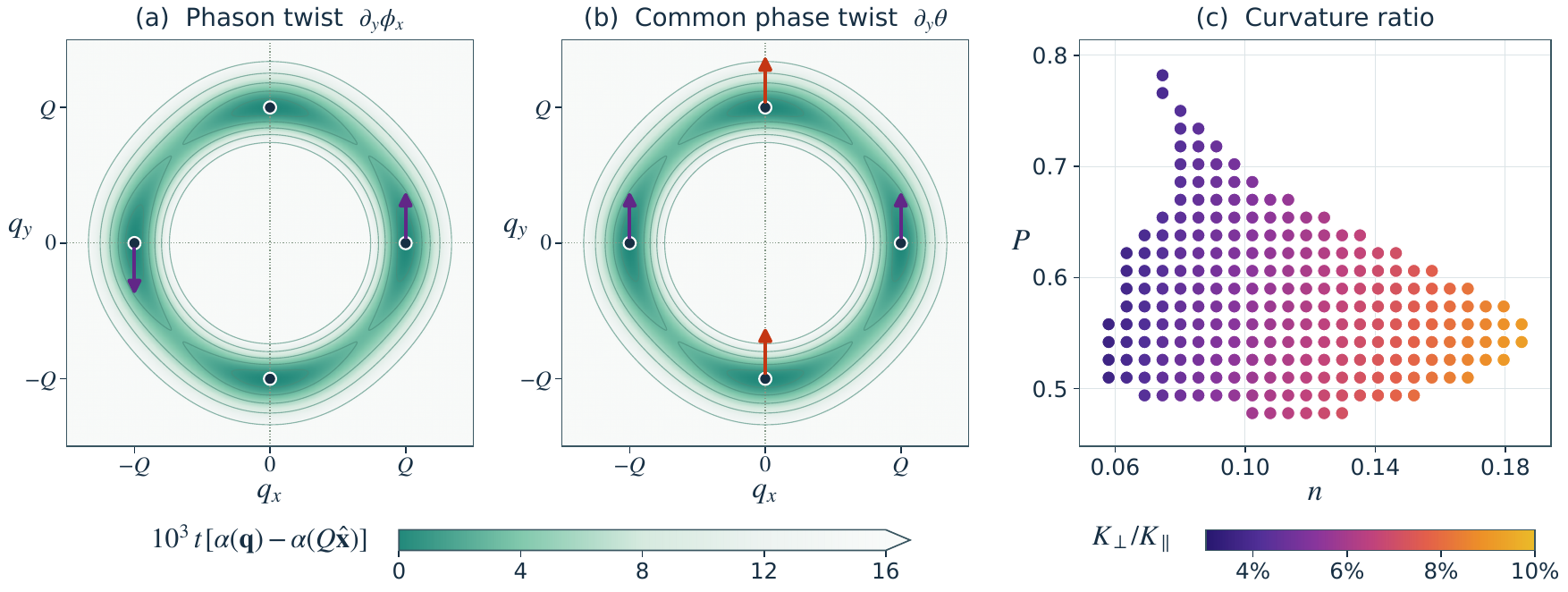}
 \caption{Quadratic GL kernel in the dilute LO2 pocket at \(U/t=4.5\)
 and \(T/t=0.04\). Panels (a) and (b) show the kernel relative to its
 minimum at \(n=0.110\) and \(P=0.670\). (a) A transverse phason gradient
 \(\partial_y\phi_x\) shifts the two momenta on the \(x\) axis
 tangentially in opposite directions (purple).
 (b) A common phase gradient \(\partial_y\theta\) shifts all four
 momenta in the same direction, forcing the pair on the \(y\) axis
 to move radially (red). (c) The color of each point in the
 \((n,P)\) plane gives the ratio \(K_\perp/K_\parallel\) of tangential
 to radial curvature.}
 \label{fig:GLtwists}
\end{figure}

Figures~\ref{fig:GLtwists}(a) and \ref{fig:GLtwists}(b)
show how the two twists displace the
pairing momenta relative to the nearly circular contours of the GL kernel.
At each \((n,P)\) we fix the normal-state chemical potentials by the
density constraints and evaluate the curvatures at the minimum of
\(\alpha(q\hat{\bm x})\). Across the dilute LO2 pocket, the ratio
\(K_\perp/K_\parallel\) falls from about \(9\%\) at \(n=0.185\) to
about \(4\%\) at \(n=0.058\) [Fig.~\ref{fig:GLtwists}(c)].

\subsection{LO1 defect scales and stiffness comparison}
For the unidirectional LO1 state with momenta $\pm Q\hat{\bm x}$,
write $\Delta_{\pm Q}=\Delta e^{i(\theta\pm\phi)}$ and $\phi=Qu$.
The common phase $\theta$ and the phason $\phi$ have energy density
\begin{equation}
 \mathcal H_{\rm LO1}=\frac12\sum_{i=x,y}\left[
 \rho_{s,i}(\partial_i\theta)^2+
 \kappa_i Q^2(\partial_i u)^2\right].
 \label{eq:lo1-elastic-sm}
\end{equation}
Independent coordinate rescalings in the
superfluid and phason sectors give
\begin{equation}
 \rho_{\rm eff}=\sqrt{\rho_{s,x}\rho_{s,y}},\qquad
 \kappa_{\rm eff}=\sqrt{\kappa_x\kappa_y}.
 \label{eq:lo1-effective-sm}
\end{equation}
With the windings written as
$n_\theta=(2\pi)^{-1}\oint d\theta$ and
$n_\phi=(2\pi)^{-1}\oint d\phi$, single-valuedness of the two
condensates requires $n_\theta\pm n_\phi\in\mathbb Z$.
The leading logarithmic defect energy is
\begin{equation}
 E_{(n_\theta,n_\phi)}^{\rm LO1}
 =\pi\bigl(\rho_{\rm eff}n_\theta^2+
 \kappa_{\rm eff}n_\phi^2\bigr)\ln(L_{\rm sys}/a)+O(1).
 \label{eq:lo1-log-energy}
\end{equation}
For the full vortex $(1,0)$, full dislocation $(0,1)$, and fractional
composite $(1/2,\pm1/2)$, we obtain the bare unbinding scales
\begin{equation}
 T_v^{\rm LO1}=\frac{\pi\rho_{\rm eff}}2,\qquad
 T_{\rm dis}^{\rm LO1}=\frac{\pi\kappa_{\rm eff}}2,\qquad
 T_{1/2}^{\rm LO1}=\frac{\pi(\rho_{\rm eff}+\kappa_{\rm eff})}{8}.
 \label{eq:lo1-scales-sm}
\end{equation}
The composite has the lowest bare scale when
$1/3<\kappa_{\rm eff}/\rho_{\rm eff}<3$.
Below this interval a full dislocation has the lowest scale, and
above it a full vortex has the lowest scale.

Near half filling, $\kappa_{\rm eff}/\rho_{\rm eff}>3$ in
the two blue-hatched bands in Fig.~3 of the main text. Full vortices
then have the lowest scale, favoring a stripe CDW upon heating.
The lower band borders the phase-separated region. A small group of
low-density LO1 points near $n=0.11$ falls below the dislocation
threshold and is left unhatched.

\section{Monte Carlo sampling algorithm}
\label{sec:mc-sampling}

On a periodic $L\times L$ lattice we impose the $V\to\infty$ constraint using
\begin{equation}
 \theta_i^{\sigma\alpha}=\theta_i+\sigma\phi_{i,\alpha},
 \qquad \sigma=\pm1,\quad \alpha=x,y,
 \label{eq:mc-sampling-fields}
\end{equation}
so $\theta_i^{+x}+\theta_i^{-x}=\theta_i^{+y}+\theta_i^{-y}\pmod{2\pi}$ at each site.
\subsection{Local and reflection-cluster updates}

A local sweep visits the two checkerboard sublattices in turn. At each
site we update the common phase $\theta_i$ and then the two phasons
$(\phi_{i,x},\phi_{i,y})$ jointly. The phasons have independent
increments and share one Metropolis decision. Each block is accepted
with probability $\min\{1,\exp(-\Delta H/T)\}$ using its full energy
change. We draw increments uniformly from symmetric intervals, tuning
the widths separately for each temperature and block toward $40\%$
acceptance during thermalization and fixing them for production.

For each Swendsen--Wang update we draw independent axes $a,a_x,a_y$
uniformly from $[0,\pi)$ for each temperature and replica. The same
axes apply at every site. The two reflections are
\begin{align}
 \mathcal R_\theta:\quad
 (\theta_i,\phi_{i,x},\phi_{i,y})
 &\mapsto(2a-\theta_i,\phi_{i,x},\phi_{i,y}),\nonumber\\
 \mathcal R_\phi:\quad
 (\theta_i,\phi_{i,x},\phi_{i,y})
 &\mapsto(\theta_i,2a_x-\phi_{i,x},2a_y-\phi_{i,y}),
 \label{eq:mc-cluster-reflections}
\end{align}
where both maps preserve the locking
constraint and leave a bond energy unchanged when applied to both
endpoints.  They are implemented directly on the four physical condensate
phases, preserving their compactness.

For each nearest-neighbor bond, let $\Delta h_{ij}$ be the change of its
full energy when only endpoint $i$ is reflected.  The bond is occupied
independently with probability
\begin{equation}
 p_{ij}=1-\exp\!\left[-\frac{\max(\Delta h_{ij},0)}{T}\right].
 \label{eq:mc-cluster-bond}
\end{equation}
We sum the $J_0$ and $J_1$ contributions to $\Delta h_{ij}$ for the
common phase, and the $J_0$ and $K$ contributions for both phasons
on one shared graph. Each connected component, including those crossing
periodic boundaries, is reflected independently with probability $1/2$.
Every ten local sweeps we update the common phase by clusters and then
build a fresh graph for the joint phason update.
\subsection{Replica exchange and sampling schedule}

We use 16 independent parallel-tempering ladders, each with one
configuration per temperature. Within a ladder, adjacent replicas
with energies $E_r,E_s$ and inverse temperatures $\beta_r,\beta_s$
exchange configurations with probability
\begin{equation}
 P_{\rm swap}=\min\!\left\{1,
 \exp\bigl[(\beta_r-\beta_s)(E_r-E_s)\bigr]\right\}.
 \label{eq:mc-replica-exchange}
\end{equation}
Every five sweeps we alternate between even and odd neighboring pairs.
We measure every ten sweeps. All runs start from ordered configurations
and use $L=32,48,64,96,128$. The last two columns give sweep counts.
\begin{center}
\small
\begin{tabular}{lccc}
\hline
$(J_1,K)$ & $T$ interval & Thermalization & Production \\
\hline
$(1,0.5)$ & $1.1$--$2.2$ & $10^5$ & $3\times10^5$ \\
$(0.3,1)$ & $1.2$--$1.6$ & $10^5$ & $3\times10^5$ \\
$(0.3,2)$, lower & $1.4$--$1.7$ & $2\times10^5$ & $5\times10^5$ \\
$(0.3,2)$, upper & $1.75$--$2.05$ & $2\times10^5$ & $5\times10^5$ \\
\hline
\end{tabular}
\end{center}